\documentclass[11pt,a4paper]{article}
\usepackage[utf8]{inputenc}
\usepackage[T1]{fontenc}
\usepackage[english]{babel}
\usepackage[margin=25mm]{geometry}
\usepackage{amsmath,amsthm}
\usepackage{newtxtext,newtxmath}
\usepackage{graphicx}
\usepackage{xcolor}
\usepackage{microtype}
\usepackage{titlesec}
\usepackage[font=small,labelfont=bf,labelsep=period,
  justification=justified,singlelinecheck=false]{caption}
\usepackage{placeins}
\usepackage{cite}
\usepackage{tabularx}
\usepackage{array}
\usepackage{makecell}
\usepackage[
  colorlinks=true,
  citecolor=blue,
  linkcolor=blue,
  urlcolor=blue
]{hyperref}

\newtheoremstyle{assumptionStyle}
 {0.7\baselineskip}
 {0.7\baselineskip}
 {\addtolength{\leftskip}{2em}\addtolength{\rightskip}{2em}}
 {}
 {\bfseries}
 {.}
 {0.5em}
 {Assumption~\thmnumber{#2}\thmnote{~(#3)}}
 
\theoremstyle{assumptionStyle}
\newtheorem{assumption}{assumption}

\hypersetup{
  pdftitle={On the velocity autocorrelation of interacting odd active particles},
  pdfauthor={Erik Kalz, Fereydoon Taheri, Christine Selhuber-Unkel, Ralf Metzler},
}
\titleformat{\section}{\large\bfseries}{\thesection}{0.65em}{}
\titleformat{\subsection}{\normalsize\bfseries}{\thesubsection}{0.65em}{}
\titlespacing*{\section}{0pt}{2.4ex plus 0.6ex minus 0.3ex}{1ex}
\titlespacing*{\subsection}{0pt}{1.9ex plus 0.5ex minus 0.2ex}{0.7ex}
\begin{document}

\begin{center}
  {\LARGE\bfseries On the velocity autocorrelation of interacting odd active 
  particles\par} \vspace{0.8em}
  {\normalsize
  Erik Kalz$^1$, Fereydoon Taheri$^2$, Christine Selhuber-Unkel$^2$ and Ralf 
  Metzler$^1$\par}
  \vspace{0.65em}
  \begin{minipage}{0.97\textwidth}
    \centering\footnotesize
    $^{1}$Institute of Physics and Astronomy, University of Potsdam, 
    D-14476 Potsdam, Germany\par
    \smallskip
    $^{2}$Institute for Molecular Systems Engineering and Advanced Materials 
    (IMSEAM), Heidelberg University, D-69120 Heidelberg, Germany\par
  \end{minipage}
  \par\vspace{0.55em}
  {\footnotesize Contact: erikkalz98@gmail.com, ralf.metzler@uni-potsdam.de\par}
\end{center}
\vspace{-0.4em}

\begin{abstract}
The velocity autocorrelation tensor of interacting active Brownian particles with 
odd (antisymmetric) mobility $\mu_\mathrm{odd}$ is derived analytically from 
first principles. Odd mobility couples a repulsive interaction force to a transverse velocity response, 
driving orbital rotation of particle pairs during contact events and generating an 
off-diagonal velocity autocorrelation function $C_v^{\rm off}(t)$ even in the 
absence of active torque or circular swimming. Starting from the exact 
contact-frame stochastic differential equations, we derive a closed moment 
hierarchy for the orbital characteristic function and solve it by a systematic 
expansion in the activity-induced coupling $\lambda \sim v_0$. At leading 
order the diagonal and off-diagonal velocity autocorrelation functions exhibit a 
two-timescale structure: an orbital oscillation at frequency $\omega_c \propto 
\mu_\mathrm{odd}$ decaying at the translational-noise rate $\tau_\mathrm{int}$, and a standard 
free-swimming decay at the rotational diffusion rate $D_r$. At first order in 
$\lambda$, a swim-orbit cross-term appears, introducing a phase shift in the 
oscillation and a slower memory tail decaying at $D_r$. A Dyson resummation of 
the hierarchy then yields the dressed propagator of the orbital mode, from which 
an effective orbital diffusion coefficient can be obtained in the adiabatic 
limit. The Dyson picture 
allows for systematically relaxing the dilute-limit assumption to a finite 
area fraction $\phi$, which 
introduces a propulsion-interaction bias $\eta$ between 
successive contact events. We show that $\eta$ is linear dependent on the 
area fraction, 
with a density-independent geometric contribution fixed by the collision flux 
at contact, and that it both modifies the fundamental oscillation in 
proportion to the approach geometry and generates a second harmonic at 
$2\omega_c$ in the power spectrum of $C_v^{\rm off}(t)$.
\end{abstract}

{\small\noindent\textbf{Keywords:} active matter, odd mobility, velocity 
autocorrelation, particle-particle interactions.\par}

\section{Introduction}
\label{sec:introduction}

The velocity autocorrelation function (VACF) is among the most direct 
statistical fingerprints of the microscopic dynamics of a particle. Specifically 
for the analysis of active motion, i.e., motion of particles that are inherently 
driven out of equilibrium \cite{ramaswamy2010mechanics,romanczuk2012active,
marchetti2013hydrodynamics,julicher2018hydrodynamic}, it has 
become a standard tool of data 
analysis \cite{schienbein1993langevin,selmeczi2005cell,bechinger2016active,
reverey2015superdiffusion,cherstvy2018non}. A prototypical model to capture the distinct 
motion patterns of active agents is the \textit{active Brownian particle} (ABP) model 
\cite{romanczuk2012active}, in which a Brownian agent is supplemented with a 
self-propulsion speed that randomises via rotational diffusion. For a single 
ABP and in the absence of interactions, the (standard, diagonal) VACF, 
$C_v^{\rm diag}(t) = \langle \mathbf{v}(t)\cdot\mathbf{v}(0)\rangle/2$ in 
$d=2$ dimensions, decays 
exponentially at the rotational diffusion rate $D_r$, encoding the progressive 
loss of orientational memory. For a class of systems termed as \textit{odd} 
\cite{fruchart2023odd}, and specifically for biologically active agents, it has 
recently been found that the pure ABP picture is insufficient to capture their 
characteristic motion patterns. Namely, organisms such as \textit{E. coli} 
\cite{lauga2006swimming}, \textit{T. majus} \cite{yang2021topologically} or 
\textit{P. vortex} \cite{li2024robust} bacteria, swimming starfish embryos 
\cite{tan2022odd} or (human) sperm \cite{zhang2016human} have the characteristic 
to swim in spiral ($d=3$) or circular ($d=2$) trajectories. In two spatial dimensions, 
such a circle swimming \cite{van2008dynamics, lowen2016chirality}, also called 
\textit{active chirality}, is particularly intriguing as it does not conflict 
with the isotropy of the motion \cite{dresselhaus2025anomalous}. The ABP model 
can be minimally extended by a constant active torque $\omega$ in the 
orientational dynamics that adequately captures such features, a model extension 
known as the \textit{active chiral particle} (ACP) \cite{liebchen2022chiral}. 
On the level of the VACF, a distinct velocity autocorrelation, the 
off-diagonal VACF, $C_v^{\rm off}(t) = \langle \mathbf{v}(t)\wedge\mathbf{v}(0)\rangle/2
= \langle v_x(t)v_y(0) - v_y(t)v_x(0)\rangle/2$ characterises this dynamics. 
For non-chiral systems, the 
off-diagonal VACF vanishes identically as the increments of the swimming 
direction are symmetrically distributed around zero. Yet, for chiral systems, 
the time-reversal symmetry is broken and $C_v^{\rm off}(t)$ becomes 
finite \cite{hargus2021odd}, a hallmark of odd motion. Both the diagonal and 
off-diagonal VACF originate from the velocity autocorrelation tensor (VACT) 
$\mathbf{C}_v(t) = C_v^{\rm diag}(t) \mathbf{1} + C_v^{\rm off}(t) 
\boldsymbol{\epsilon}$, the most general transport tensor for two-dimensional 
isotropic systems \cite{dresselhaus2025anomalous}. $\boldsymbol{\epsilon}$ here
is the fully antisymmetric Levi-Civita symbol that characterises the off-diagonal 
part of the VACT and encodes the off-diagonal VACF. The latter is directly 
proportional to the active chirality, 
$C_v^{\rm off}(t) \sim \omega t,\, t \ll D_r^{-1}$, and thus behaves odd under 
the inversion of chirality, $\mathbf{C}_v(t) \to \mathbf{C}_v(t)^\mathrm{T}$ 
for $\omega \to -\omega$. Here $(.)^\mathrm{T}$ is the usual matrix transpose 
that only affects the off-diagonal elements in this case, 
$\mathbf{C}_v(t)^\mathrm{T} = C_v^{\rm diag}(t) \mathbf{1} - C_v^{\rm off}(t) 
\boldsymbol{\epsilon}$. Measuring a finite off-diagonal VACF thus allows both 
identification and quantitative characterisation of the active chirality in 
the system. Moreover, recent theoretical literature suggests that besides the 
finite off-diagonal VACF to indicate chirality, both VACF components further 
even oscillate at the typical swimming frequency $\omega$ and decay at rate
$D_r$ \cite{lowen2020inertial,pattanayak2026inertia, caprini2026modeling, 
joshi2026analytical}, an even stronger indicator of active chirality.

Yet, not all active systems with an oscillating off-diagonal VACF are composed of
single-particle circle swimmers. 
Preliminary experiments on \textit{Dictyostelium discoideum} 
amoeba, a model organism for 
eukaryotic chemotaxis and collective migration~\cite{rappel2002establishing, 
tweedy2020seeing}, indicate a pronounced off-diagonal and oscillating signal 
$C_v^{\rm off}(t) \neq 0$ in the interaction regime, whereas isolated, 
non-interacting cells show no such signal; a detailed account of these 
measurements will be presented elsewhere. Individual amoeba trajectories in 
this system are not circular: they lack persistent curvature, consistent with 
a vanishing off-diagonal VACF in the single-cell case, which would rule out a 
circle-swimmer interpretation. A finite off-diagonal VACF with pronounced 
oscillations, by contrast, appears to develop for interacting amoeba, pointing 
to an origin in many-body interactions rather than single-particle dynamics.
A similar phenomenology of an oscillating 
off-diagonal VACF in a many-body system is seen in a broader class of odd 
systems in equilibrium \cite{kalz2024oscillatory,langer2024dance} and is expected 
to arise in nonequilibrium (active) system as well. The latter includes a broad 
variety of systems ranging from many-body biological systems 
\cite{drescher2009dancing} over synthetic magnetic colloidal particles that 
are rotated by an external magnetic field \cite{soni2019odd,massana2021arrested,
nelson2025topological} towards active (colloidal) spinner lattices 
\cite{bililign2022motile, vyas2026two} and up to macroscopic active chiral 
systems \cite{scholz2018rotating,yang2020robust}, and are even expected to appear 
in human crowd dynamics \cite{gu2025emergence}. All these systems share the 
characteristic
behaviour of particles, when (repulsively) interacting, feature a co-rotation 
also termed as \textit{mutual rolling} \cite{kalz2022collisions} rather than a 
backscattering~\cite{massana2021arrested, scholz2018rotating, drescher2009dancing}. 
In all these systems the underlying 
mechanism is the same: an antisymmetric coupling between (central) interaction-force
and velocity response drives a transverse displacement. In the general context,
this is encoded in an \textit{odd mobility tensor} \cite{poggioli2023odd, 
kalz2026reversal}, $\boldsymbol{\mu} = \mu_\mathrm{sym}\mathbf{1} + \mu_\mathrm{odd}\boldsymbol{\epsilon}$.
The off-diagonal component $\mu_\mathrm{odd}$, often referred to as \textit{odd mobility} 
or \textit{Hall mobility}, couples a force along $\hat{\mathbf{x}}$ to a velocity 
response along $\hat{\mathbf{y}}$. In the context of an external drift, this 
effect is also known as a Hall drift or lift force of the 
particle~\cite{reichhardt2019active,lier2023lift}. When two particles with an
odd mobility interact via a central repulsive force of magnitude $f$, the 
transverse force 
response drives the orbital angle $\varphi$ of their separation vector to rotate 
at a rate $\omega_c = 2\mu_\mathrm{odd} f/\sigma$, where $\sigma$ is the 
(effective) particle diameter. We stress that this happens 
even in the absence of an active torque: the emerging orbital rotation of the 
particle pair is a consequence of the mobility 
response rather than of the single-particle chirality. In fact, the ACP model 
itself cannot reproduce such a transverse force component:
whereas the active chirality is known to lead to \textit{odd diffusive} behaviour,
a diffusion tensor with antisymmetric components \cite{muzzeddu2022active}, it 
does not automatically yield an odd mobility that would encode such transverse 
interaction component \cite{kalz2026tracer}, and needs to be supplemented 
with that artificially \cite{kuroda2026designing}.

In this work, we therefore consider the minimal modelling approach
 to this problem: we 
supplement two interacting ABPs with an odd mobility to introduce a transverse 
interaction-force component. We then derive the VACF components analytically after
changing into the relative particle dynamics under the assumptions of a 
constant interaction 
force for simplification. We find a coupled hierarchy of moment equations for 
the orbital and orientational degrees of freedom, as the active swimming 
direction and mean-direction of interaction are not independent. We introduce a
systematic closure of this moment hierarchy, which is reminiscent of typical hydrodynamic 
active matter hierarchies that appear ubiquitously in the kinetic theory of 
active matter~\cite{bertin2006boltzmann, bertin2009hydrodynamic, ihle2011kinetic,
cates2013active, te2023derive, kalz2024field}. With our work, we introduce a 
systematic mapping of subsequent orders of the hierarchy to the Dyson formalism,
familiar from quantum field theory \cite{peskin2008introduction} or the
projection-operator formalism of nonequilibrium statistical mechanics 
\cite{grabert1982projection}, that allows for an exact solution. We recover 
standard analytical simplifications of active hierarchies such as the adiabatic 
closure to truncate the
(otherwise infinite) hierarchy as a specific limit scenario\footnote{The 
adiabatic closure of an active hydrodynamic hierarchy attributes all dynamics 
to the slowest and conserved mode, the density, and sets fast modes to 
their quasi-stationary values. Even though this procedure might miss dynamic 
effects of the fast modes, it is expected to accurately capture, e.g., phase 
behaviour. It, however, has recently been shown that the naive adiabatic 
closure of simply setting higher modes to their stationary value fails, as 
they contribute hidden timescales to the coarseing, and have to be dealt with care
\cite{burekovic2026active}.}. In particular, 
via the Dyson resummation, integrating out the fast orientational
modes generates a frequency-dependent self-energy correction to the orbital propagator,
from which an effective orbital diffusion coefficient $D_\varphi^{\rm swim}$ and an
oscillation-frequency renormalisation can be extracted systematically.
This perspective provides a conceptually transparent and computationally tractable route to
the dressed VACF at all orders within the truncated subspace, and naturally extends to
finite-density corrections via a modified source term in the Dyson equation. 
Besides its conceptual power this systematic closure of hydrodynamic 
hierarchies is relatively unique in the literature. We only are aware of 
Ref.~\cite{kurzthaler2017intermediate} in which an emerging hierarchy in the 
dynamics of a Brownian circle swimmer is closed with a similar Dyson resummation.

Specifically, in this paper, we derive the full velocity autocorrelation tensor 
$\mathbf{C}_v(t)$ for two interacting ABPs with odd mobility from first 
principles, using an exact moment hierarchy whose structure we expose and then 
systematically close. We show that at zeroth order in the self-propulsion 
coupling $\lambda = v_0/\sigma$ the VACF exhibits a two-timescale 
structure---orbital oscillation at $\omega_c$ decaying at $\tau_\mathrm{int}$, 
and free-swimming decay at $D_r$---and that the off-diagonal component is 
generated entirely by the interaction and vanishes in the limit $\mu_\mathrm{odd} 
\to 0$. At first order in $\lambda$ a swim-orbit cross-term appears, introducing 
a phase shift and a slower memory tail. The Dyson resummation then yields a 
dressed orbital propagator from which $D_\varphi^{\rm swim} = \lambda^2/(D_r + 
3\tau_\mathrm{int})$ is obtained in the adiabatic limit, together with a 
frequency renormalisation that is invisible to the standard adiabatic closure. 
Finally, relaxing the dilute-limit assumption to a finite area fraction $\phi$ 
captures a orientational bias $\eta$ that generates a second harmonic at
$2\omega_c$ in the power spectrum of $C_v^{\rm off}$. 
To lowest order $\eta$ consists of a geometric approach 
contribution $\eta_\mathrm{geo}$ and a propulsion-interaction bias 
$\eta_\mathrm{mem} \sim \lambda\phi/D_r$ which encodes the memory due to 
repeated collisions beyond the dilute limit. These central
analytical predictions are corroborated by numerical simulations of the stochastic 
angular equations and  two-body Brownian dynamics simulations.

The paper is organised as follows: Section~\ref{sec:model} introduces the model, 
derives the stochastic contact-frame dynamics, and establishes the exact 
moment hierarchy. Section~\ref{sec:dilute_results} solves the hierarchy
perturbatively to $\mathcal{O}(\lambda^1)$ under the dilute-limit assumption. 
Section~\ref{sec:dyson} develops the Dyson resummation and discusses the 
adiabatic limit and the crossover between approximation levels. 
Section~\ref{sec:density} relaxes the dilute assumption and derives density
corrections including the second harmonic. Section~\ref{sec:discussion}, finally, 
discusses the results and their connections to experiment and to broader 
questions in the theory of odd active matter.

\section{Model formalism and exact equations}
\label{sec:model}

\subsection{The two-body contact system}
\label{sec:contact_system}

We consider a pair of ABPs in two
spatial dimensions. In the absence of interactions, the position 
$\mathbf{r}_i(t)\in\mathbb{R}^2$ and self-propulsion angle
$\theta_i(t)\in[0,2\pi)$ of each particle $i\in\{1,2\}$ evolve
according to the overdamped Langevin
equations~\cite{romanczuk2012active,elgeti2015physics,ramaswamy2010mechanics}
\begin{align}
 \dot{\mathbf{r}}_i &= v_0\,\hat{\mathbf{e}}(\theta_i) + \sqrt{2D_t}\,\boldsymbol{\xi}_i\,,
 \label{eq:ABP_r}\\
 \dot\theta_i &= \sqrt{2D_r}\,\zeta_i\,,
 \label{eq:ABP_theta}
\end{align}
where $\hat{\mathbf{e}}(\theta) = (\cos\theta,\sin\theta)^\mathrm{T}$ is the
unit orientation vector, $v_0$ the self-propulsion speed\footnote{An 
alternative formulation to the ABP model replaces the 
constant speed $v_0$ with a velocity-dependent Rayleigh-Helmholtz friction 
$\tau_\mathrm{int}(v)=-\alpha+\beta v^2$, whose effective speed potential is quartic 
in $v$~\cite{schweitzer1998complex, erdmann2000brownian,romanczuk2012active}. 
Further, distributing $v_0$ and $D_r$ across a population generates 
non-Gaussian displacement statistics \cite{khadem2021transport} in agreement 
with preliminary experimental measurements on 
\textit{Dictyostelium discoideum} amoeba~\cite{lemaitre2023nongaussian}.} and
$D_t$, $D_r$ the translational and rotational diffusion coefficients,
respectively. $\boldsymbol{\xi}_i$ and $\zeta_i$ are independent
Gaussian white-noise processes with correlation $\langle\xi_{i,\alpha}(t)
\xi_{j,\beta}(t')\rangle = \delta_{ij}\delta_{\alpha\beta}\delta(t-t')$
and $\langle\zeta_i(t)\zeta_j(t')\rangle = \delta_{ij}\delta(t-t')$, where
Greek indices $\alpha, \beta$ label Cartesian components, and Latin 
indices $i,j$ label particles.

Before introducing interactions into the Langevin equation, it is instructive 
to recall the two timescales that govern the free dynamics of a single ABP. The
mean-squared displacement (MSD) of an isolated ABP directly follows from 
equations~\eqref{eq:ABP_r} and~\eqref{eq:ABP_theta} as \cite{peruani2007self, 
elgeti2015physics,romanczuk2012active}
\begin{equation}
 \langle |\Delta\mathbf{r}(t)|^2 \rangle = 4D_t t
 + 4D_a\left[t - \frac{1-\mathrm{e}^{-D_r t}}{D_r}\right],
\label{eq:msd}
\end{equation}
which exhibits a crossover from effectively ballistic behaviour, 
$\langle|\Delta\mathbf{r}|^2\rangle
\sim 4(D_t + D_a t)t \approx 4D_a t^2$, at $t \ll D_r^{-1}$ to enhanced diffusion,
$\langle|\Delta\mathbf{r}|^2\rangle \sim 4(D_t + D_a)\,t$, at $t \gg D_r^{-1}$, 
where $D_a = v_0^2/2D_r$ is the bare active diffusion coefficient. The
rotational diffusion time $D_r^{-1}$ thus sets the scale on which orientational 
memory is erased on a single-particle level. 

A natural single-particle extension of the ABP model that does produce a finite 
off-diagonal VACF is the ACP model~\cite{liebchen2022chiral}. In this model, 
an active torque $\omega$
is added to the rotational dynamics of equation~\eqref{eq:ABP_theta},
\begin{equation}
 \dot\theta_i = \omega + \sqrt{2D_r}\,\zeta_i.
 \label{eq:ABP_theta_chiral}
\end{equation}
In the noise-free limit this drives the particle along closed circles of 
radius $v_0/\omega$ \cite{van2008dynamics,kummel2013circular}, and 
further renormalizes the active diffusion coefficient to $D_a^\omega = 
v_0^2 /(2D_r(1 + (\omega/D_r)^2))$ in the presence of noise. 
Because the orientation now rotates at the rate $\omega$ 
while decorrelating at the rate $D_r$, the velocity correlation of the ACP model
has both components, a diagonal and off-diagonal VACF, which can be evaluated 
exactly as
\begin{align}
 C_v^\mathrm{diag}(t) &= \frac{v_0^2}{2}\,\mathrm{e}^{-D_r t}\cos(\omega t), 
\intertext{and}
C_v^\mathrm{off}(t) &= \frac{v_0^2}{2}\,\mathrm{e}^{-D_r t}\sin(\omega t).
\end{align}
The active torque thus introduces finite off-diagonal velocity autocorrelations, 
which can be seen, most directly from the short-time behaviour $C_v^\mathrm{off}(t) \sim \omega t$ 
at $t\ll D_r^{-1}$. The latter further can be used to infer the handedness of 
the circular motion of the process. 
The diffusion tensor is the time integral of the velocity 
correlation tensor, so that $\mathbf{D} = \left(D_t + D_a^\omega\right)
\mathbf{1} + \omega D_a^\omega\,\boldsymbol{\epsilon}/D_r$ is 
\textit{odd} \cite{hargus2021odd}: it carries an antisymmetric component 
proportional to $\omega$. Here $\mathbf{1}$ is the $2\times 2$ identity matrix
and $\boldsymbol{\epsilon}$ is the two-dimensional Levi-Civita symbol
($\epsilon_{xy}=-\epsilon_{yx}=1$, $\epsilon_{xx}=\epsilon_{yy}=0$).
The MSD, by contrast, is a scalar and follows from the
diagonal component alone, $\langle|\Delta\mathbf{r}(t)|^2\rangle =
 4\int_0^t\mathrm{d}s\,(t-s)\, C_v^\mathrm{diag}(s)$ together with the translational
contribution, yielding \cite{sevilla2016diffusion, pattanayak2024impact}
\begin{equation}
 \langle |\Delta\mathbf{r}(t)|^2 \rangle = 4D_t t
 + 4D_a^\omega\left[t - \frac{D_r^2 - \omega^2}{D_r^2 + \omega^2}\, 
 \frac{1 - \mathrm{e}^{-D_r t}\cos(\omega t)}{D_r} 
 - \frac{2 \omega}{D_r^2 + \omega^2}\, \mathrm{e}^{-D_r t}\sin(\omega t)\right],
\label{eq:msd_chiral}
\end{equation}
which exhibits characteristic oscillations at frequency $\omega$ in the 
crossover regime from ballistic to diffusive behaviour. These oscillations are 
also a fingerprint of the active torque, but they are not a 
fingerprint of oddness: being a trace, the MSD contracts the antisymmetric 
part of $\mathbf{D}$ away and is blind to it.

In fact, also the response to an isotropic force (external or 
interaction) is non-odd in the ACP model. To show that, we supplement 
equation~\eqref{eq:ABP_theta_chiral} with a force $\mathbf{f}$ acting through 
the bare, isotropic mobility $\boldsymbol{\mu}
= \mu_\mathrm{sym} \mathbf{1}$. The Fokker-Planck equation for the joint 
probability density function $P(\mathbf{r},\theta,t)$, such that the probability
to find the particle within the positional interval 
$[\mathbf{r},\mathbf{r}+\mathrm{d}\mathbf{r}]$ with orientation 
$[\theta,\theta+\mathrm{d}\theta]$ at time t is 
$P(\mathbf{r},\theta,t) \mathrm{d}\mathbf{r}\mathrm{d}\theta$, then reads 
\cite{risken1989fokker}
\begin{equation}
 \frac{\partial }{\partial t} P(\mathbf{r},\theta,t) = D_t\nabla^2 P
  -\nabla\cdot\left[\left(\mu_\mathrm{sym}\mathbf{f}
 + v_0\hat{\mathbf{e}}(\theta)\right)P\right] 
 - \omega\,\frac{\partial}{\partial \theta} P + D_r\,\frac{\partial^2}{\partial 
 \theta^2} P,
 \label{eq:FP_chiral}
\end{equation}
where $\nabla = \partial/\partial \mathbf{r}$ denotes the spatial derivative.
The first two angular moments of $P$ \cite{te2020relations}, the density 
$\rho = \int\mathrm{d}\theta\,P$ and the polarisation $\mathbf{p} = 
\int\mathrm{d}\theta\,\hat{\mathbf{e}}(\theta)P$, obey
\cite{cates2013active,solon2015active,kalz2024field}
\begin{align}
 \frac{\partial }{\partial t} \rho(\mathbf{r},t) &= -\nabla\cdot\left[\mu_\mathrm{sym} 
 \mathbf{f} \rho  + v_0\mathbf{p}\right] + D_t\nabla^2\rho,
 \label{eq:FP_rho}\\
 \intertext{and}
\frac{\partial }{\partial t} \mathbf{p}(\mathbf{r},t) &= -\frac{v_0}{2}\nabla\rho
 - \left(D_r\mathbf{1} - \omega\boldsymbol{\epsilon}\right)\mathbf{p}
 + \mathcal{O}\left(\mathbf{Q},\,\mathbf{f}\cdot\nabla\mathbf{p}\right),
 \label{eq:FP_p}
\end{align}
where the torque entered equation~\eqref{eq:FP_p} through
$\partial\hat{\mathbf{e}}/\partial\theta = \boldsymbol{\epsilon}\hat{\mathbf{e}}$
and the rotational noise through $\partial^2\hat{\mathbf{e}}/\partial\theta^2 = 
-\hat{\mathbf{e}}$. $\mathcal{O}(\mathbf{Q})$ denotes higher-order nematic 
contributions. Eliminating the polarisation adiabatically \cite{tjhung2018cluster, 
te2023derive, kalz2024field, burekovic2026active}, that is, tying the 
dynamics of $\mathbf{p}(\mathbf{r},t)$ to those of $\rho(\mathbf{r},t)$ 
via eliminating $\partial\mathbf{p}/\partial t$ and the higher-order terms, gives 
$\mathbf{p} = -v_0 (D_r\mathbf{1}-\omega\boldsymbol{\epsilon})^{-1}\nabla\rho /2$.
Inserting this adiabatic polarisation into equation~\eqref{eq:FP_rho} closes the
density equation as
\begin{align}
  \frac{\partial}{\partial t}\rho(\mathbf{r},t) =
\nabla\cdot \left[ \mathbf{D}\nabla\rho - \boldsymbol{\mu}\mathbf{f}\rho\right],
\end{align}
with the odd diffusion tensor $\mathbf{D} = (D_t + D_a^\omega)\mathbf{1} 
+ \omega\,D_a^\omega\, \boldsymbol{\epsilon}/ D_r$ and the symmetric mobility 
$\boldsymbol{\mu} = \mu_\mathrm{sym}\mathbf{1}$. That the mobility is unchanged 
by chirality is a consequence of the fact that the force to the lowest order 
only appears in the isotropic drift and never in the polarisation balance, so 
the inversion that converts $\omega$ into an antisymmetric tensor acts on 
$\nabla\rho$ and not on $\mathbf{f}\rho$. The widely used ACP model 
\cite{liebchen2022chiral}, even though it shows an off-diagonal VACF signal
for a free swimmer, cannot produce a transverse response (encoded in an odd mobility)
to forces. 

Having a finite off-diagonal and oscillating VACF in the absence of 
single-particle circular trajectories ($\omega=0$ in equation
\eqref{eq:ABP_theta_chiral}) thus requires a more sophisticated 
model. As we see the effect appearing with cell-cell interactions, we focus 
on introducing those as 
minimalistic particle-particle interactions into the positional Langevin equation 
\eqref{eq:ABP_r}, that is modified according to
\begin{equation}
 \dot{\mathbf{r}}_i = v_0\,\hat{\mathbf{e}}(\theta_i)
 + \boldsymbol{\mu}\mathbf{f}_i^{\rm int}
 + \sqrt{2D_t}\,\boldsymbol{\xi}_i\,,
 \label{eq:full_Langevin}
\end{equation}
where the interaction force $\mathbf{f}_i^{\rm int}$ is assumed central and
repulsive, directed along the line of the particle centres: $\mathbf{f}_1^{\rm int} = 
f(r)\hat{\mathbf{n}}$ and $\mathbf{f}_2^{\rm int} = -f(r)\hat{\mathbf{n}}$ 
by Newton's third law, where $r = |\mathbf{r}_1 - \mathbf{r}_2|$, and 
$\hat{\mathbf{n}} = (\mathbf{r}_1-\mathbf{r}_2)/r$ is the unit vector pointing 
from  particle 2 to  particle 1. We restrict ourselves to repulsive 
interactions, i.e., $f(r)>0$ for $r<\sigma$, which defines the length-scale 
of the interaction. The interaction force is mediated by 
the \textit{odd mobility} tensor \cite{kalz2022collisions,poggioli2023odd,
kalz2024oscillatory,kalz2026reversal}
\begin{equation}
 \boldsymbol{\mu} = \mu_\mathrm{sym}\,\mathbf{1} + \mu_\mathrm{odd}\,\boldsymbol{\epsilon}, 
\end{equation}
where $\mu_\mathrm{sym}>0$ is the symmetric (ordinary) mobility, and 
$\mu_\mathrm{odd}\in\mathbb{R}$ is the antisymmetric (odd) mobility. The 
latter now introduces a transverse response on the interaction force 
\cite{caprini2026modeling}, i.e., for an 
assumed interaction-force pointing along the $x$-direction $\mathbf{f}^\mathrm{int}_i 
\propto \hat{\mathbf{n}} \parallel \hat{\mathbf{e}}_x$, the interaction between
 particle 1 and 2 contributes $\langle \dot{\mathbf{r}}_1 \rangle|_\mathrm{int}
= \mu_\mathrm{sym}\hat{\mathbf{e}}_x - \mu_\mathrm{odd}\hat{\mathbf{e}}_y$ to
the motion of  particle 1 and $\langle \dot{\mathbf{r}}_2 \rangle|_\mathrm{int} 
= -\mu_\mathrm{sym}\hat{\mathbf{e}}_x + \mu_\mathrm{odd}\hat{\mathbf{e}}_y$ to 
the motion of  particle 2. Such effect is known as a \textit{mutual rolling} 
of interacting particles in literature \cite{kalz2022collisions}. In the context 
of an external drift, this 
transverse response-drift $\propto \pm \mu_\mathrm{odd}\hat{\mathbf{e}}_y$ is 
also known as a Hall-drift of the particle. 

Interactions further introduce a second, independent timescale on the motion: the
time required for translational noise alone to randomise the relative position of two
particles in contact is of order
\begin{equation}
 \tau_\mathrm{int}^{-1} = \frac{\sigma^2}{2D_t}.
\label{eq:gamma}
\end{equation}
The interaction-induced timescale $\tau_\mathrm{int}^{-1}$ together with the 
activity-induced timescale $D_r^{-1}$, will be seen to govern qualitatively
distinct contributions to the velocity autocorrelation tensor: orbital correlations
established during contact decay at rate $\tau_\mathrm{int}$, while the memory of 
the self-propulsion direction at the moment of contact erases on the different
timescale $D_r^{-1}$.

\subsection{Reduction to contact dynamics}
\label{sec:contact_reduction}

Owing to the radial symmetry of the central interaction force, we introduce 
polar coordinates $(r, \varphi)$ centred on  particle 2 such that
$\mathbf{r}_1-\mathbf{r}_2 = r(\cos\varphi,\sin\varphi)^\mathrm{T}$.
The radial and orbital components of the relative dynamics are
\begin{align}
 \dot r &= 2\mu_\mathrm{sym} f(r)
 + v_0\bigl[\hat{\mathbf{e}}(\theta_1)-\hat{\mathbf{e}}(\theta_2)\bigr]
 \cdot\hat{\mathbf{n}}(\varphi)
 + \sqrt{4D_t}\,\xi_r \,,
 \label{eq:rdot}\\[4pt]
 r\dot\varphi &= -2\mu_\mathrm{odd} f(r)
 + v_0\bigl[\hat{\mathbf{e}}(\theta_1)-\hat{\mathbf{e}}(\theta_2)\bigr]
 \cdot\hat{\boldsymbol{\tau}}(\varphi)
 + \sqrt{4D_t}\,\xi_\varphi \,,
 \label{eq:phidot}
\end{align}
where $\hat{\mathbf{n}}(\varphi) = (\cos\varphi,\sin\varphi)^\mathrm{T}$ is the unit normal vector as before, $\hat{\boldsymbol{\tau}} = (-\sin\varphi,\cos\varphi)^\mathrm{T}$ is the
unit tangent, and $\xi_r$, $\xi_\varphi$ are the radial and tangential
projections of the combined translational noise
$(\boldsymbol{\xi}_1-\boldsymbol{\xi}_2)/\sqrt{2}$, each carrying the
variance $4D_t$. To proceed, we impose the following assumption:

\begin{assumption}[Constrained contact]
\label{ass:A1}
Throughout a contact event the pair separation is held fixed at $r(t)=\sigma$,
so that the force magnitude $f(r(t)) = f(\sigma)\equiv f$ is a constant
parameter of the reduced dynamics.
\end{assumption}

\begin{figure}[t]
 \centering
 \includegraphics[width=0.72\linewidth]{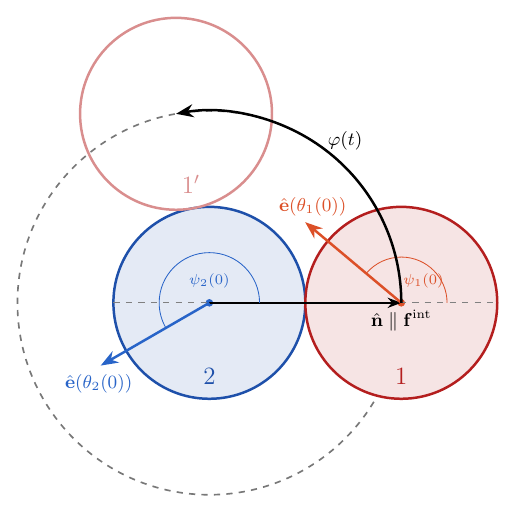}
 \caption{Two active Brownian particles of diameter $\sigma$ are shown at 
 constrained contact,
 with particle 2 fixed at the origin and particle 1 at separation $\sigma$
 along the positive $x$-axis. The contact frame is defined by setting
 $\varphi(0) = 0$, aligning the line of centres with $\hat{\mathbf{n}}$, the direction of interaction force. Both particles are self-propelled along the directions 
 $\hat{\mathbf{e}}(\theta_1(0))$ and $\hat{\mathbf{e}}(\theta_2(0))$;
 the angles $\psi_i(t) = \theta_i(t) - \varphi(t)$ measure the relative difference 
 between self-propulsion and interaction force and $\psi_i(0) = \theta_i(0)$ in the contact frame. $\varphi(t)$ illustrates the interaction-induced 
 orbital rotation driven by the odd mobility at rate $\omega_c = 2\mu_\mathrm{odd} f/\sigma$.}
 \label{fig:contact_geometry}
\end{figure}

We note that assumption~\ref{ass:A1} is \emph{not} a constraint
on the interaction potential, but rather on the relative coordinate dynamics. 
Physically this is the statement that the radial relaxation is fast compared 
with the angular dynamics it drives. This allows us to view 
equation~\eqref{eq:rdot} as a constraint,
and the system is fully described by the reduced state 
$(\varphi(t), \theta_1(t), \theta_2(t))$, which evolves according to the 
closed systems of stochastic differential equations
\begin{align}
 \dot\varphi &= -\omega_c
 + \frac{v_0}{\sigma}\bigl[
 \sin(\theta_1-\varphi) - \sin(\theta_2-\varphi)
 \bigr]
 + \frac{\sqrt{4D_t}}{\sigma}\,\xi_\varphi,
 \label{eq:Sphi}\\[4pt]
 \dot\theta_i &= \sqrt{2D_r}\,\zeta_i\,, \qquad i=1,2,
 \label{eq:Stheta}
\end{align}
where the orbital frequency
\begin{equation}
 \omega_c = \frac{2\mu_\mathrm{odd} f}{\sigma} 
 \label{eq:omega_c}
\end{equation}
is the fundamental quantity which encodes the effect of the odd mobility 
on the contact dynamics and vanishes if and only if $\mu_\mathrm{odd} = 0$. 
A sketch of the 
considered contact dynamics can be seen in figure~\ref{fig:contact_geometry}. 

The noise terms $\xi_\varphi$, $\zeta_1$ and $\zeta_2$ appearing
in equations~\eqref{eq:Sphi} and \eqref{eq:Stheta} are mutually
independent. However, $\xi_\varphi$ appears with opposite sign in the
equation for $\dot\varphi$ and in the equation for
$\dot\psi_i \equiv \dot\theta_i - \dot\varphi$ (the rate of change of
the relative orientation), which introduces anticorrelations between
the orbital degree of freedom and each relative angle. $\varphi(t)$ is coupled 
to the full history of $\theta_i(s)$ for $s\in[0,t]$, while the $\theta_i$ 
dynamics remain exactly decoupled
from $\varphi$. This asymmetry is of fundamental importance for the structure of the
moment hierarchy derived below. Since $\dot\theta_i =
\sqrt{2D_r}\,\zeta_i$ with $\zeta_i$ independent of all other
processes, the exact solution $\theta_i(t) = \theta_i(0) +
\sqrt{2D_r}\,W_i(t)$, where $W_i(t)$ is a standard Brownian
motion implies the exact relation
\begin{equation}
 \left\langle \mathrm{e}^{iq\theta_i(t)}\,g_0\right\rangle
 = \mathrm{e}^{-q^2 D_r t}\,\left\langle \mathrm{e}^{iq\theta_i(0)}\,g_0\right\rangle
 \label{eq:exact_theta}
\end{equation}
for an weight $g_0$ and $q\in\mathbb{Z}$. The analogous statement does, however,
\emph{not} hold for $\varphi(t)$, whose history is raleted to the paths
$\{\theta_i(s);\, 0\leq s\leq\tau\}$ through equation~\eqref{eq:Sphi}.

We define the \emph{contact frame} by setting $\varphi(0) = 0$ for
each contact event, aligning the positive $x$-axis with the line of
centres at the moment of first contact. Since the scalar VACF components
$C_v^{\rm diag}$ and $C_v^{\rm off}$ are rotationally invariant,
they are independent of this coordinate choice. Fixing it eliminates the
need for an angular average over contact approach directions.

In the contact frame, the \emph{relative orientation} of particle $i$
at contact thus is
\begin{equation}
 \psi_i(0) \equiv \theta_i(0) - \varphi(0) = \theta_i(0), 
 \label{eq:psi_def}
\end{equation}
for $t=0$, yet $\psi_i(t) = \theta_i(t) - \varphi(t)$ in general.
Physically, $\psi_i(0)$ measures the angle between
particle $i$'s self-propulsion direction and the line of centres at
the moment of contact. Specifically, $\psi_i(0) = \pi$ corresponds
to particle $i$ swimming directly toward its partner (radially inward),
$\psi_i(0) = 0$ to swimming radially outward, and
$\psi_i(0) = \pm\pi/2$ to swimming tangentially along the contact
surface. The real part $\mathrm{Re}[\langle\exp(\mathrm{i}\psi_i(0))\rangle] =
\langle\cos\psi_i(0)\rangle$ thus measures the mean radial alignment and
$\mathrm{Im}[\langle\exp(\mathrm{i}\psi_i(0))\rangle] =
\langle\sin\psi_i(0)\rangle$ measures the mean tangential alignment of
the self-propulsion direction relative to the interaction force at
the moment of contact. The distribution of $\psi_i(0)$ encodes
the correlations between self-propulsion directions and contact
geometry, whose structure will be the physical content of assumption~\ref{ass:A2} below.

\subsection{Velocity autocorrelation tensor}
\label{sec:velocity_tensor}

The velocity of  particle 1 during a contact event consists of three
contributions,
\begin{equation}
 \mathbf{v}_1(t) =
 f(\mu_\mathrm{sym}\,\mathbf{1}+\mu_\mathrm{odd}\,\boldsymbol{\epsilon})\,\hat{\mathbf{n}}(\varphi(t))
 + v_0\,\hat{\mathbf{e}}(\theta_1(t))
 + \sqrt{2D_t}\,\boldsymbol{\xi}_1(t),
 \label{eq:v_decomp}
\end{equation}
which we label the interaction velocity $\mathbf{v}_1^{\rm int}(t) = 
f(\mu_\mathrm{sym}\mathbf{1}+\mu_\mathrm{odd}\boldsymbol{\epsilon})\, 
\hat{\mathbf{n}}(\varphi(t))$, the (active) swimming velocity
$\mathbf{v}_1^{\rm sw}(t) = v_0\hat{\mathbf{e}}(\theta_1(t))$
and the translational noise contribution, respectively. We note that
$(\mu_\mathrm{sym}\mathbf{1}+\mu_\mathrm{odd}\boldsymbol{\epsilon})\, \hat{\mathbf{n}}(\varphi) =
(\mu_\mathrm{sym}\cos\varphi + \mu_\mathrm{odd}\sin\varphi, 
\mu_\mathrm{sym}\sin\varphi - \mu_\mathrm{odd}\cos\varphi)^\mathrm{T}$, such that the magnitude 
of the interaction-driven velocity is $f(\mu_\mathrm{sym}^2+\mu_\mathrm{odd}^2)^{1/2}$ and 
independent of the orbital angle.

The velocity autocorrelation tensor is defined as the outer
product $\mathbf{C}_v(t) = \langle\mathbf{v}_1(t + t_0)\otimes\mathbf{v}_1(t_0)\rangle$, where for
two vectors $\mathbf{a}$, $\mathbf{b}$ the outer product $\mathbf{a}\otimes\mathbf{b}$
is the matrix with components $(\mathbf{a}\otimes\mathbf{b})_{\alpha\beta} =
a_\alpha b_\beta$. Isotropy in the contact frame, together with the
broken time-reversal symmetry due to odd mobility, restricts the
tensor to the form $\mathbf{C}_v(t) = C_v^{\rm diag}(t)\,\mathbf{1}
+ C_v^{\rm off}(t)\,\boldsymbol{\epsilon}$ \cite{dresselhaus2025anomalous}, 
yet does not interfere with stationarity \cite{kalz2024oscillatory}, for which 
we can set $t_0=0$ without loss of generality. The scalar components thus are
\begin{align}
 C_v^{\rm diag}(t) &= \langle\mathbf{v}_1(t)\cdot\mathbf{v}_1(0)\rangle/2 = \langle
 v_{1,x}(t)v_{1,x}(0) + v_{1,y}(t)v_{1,y}(0)\rangle/2,
 \label{eq:Cdiag_def}\\
 C_v^{\rm off}(t) &=
 \langle\mathbf{v}_1(t)\wedge\mathbf{v}_1(0)\rangle /2 
 =\langle v_{1,x}(t)v_{1,y}(0)
 - v_{1,y}(t)v_{1,x}(0)\rangle/2,
 \label{eq:Coff_def}
\end{align}
where $\mathbf{a}\wedge\mathbf{b} = a_x b_y - a_y b_x$ denotes the two-dimensional cross product. 
The diagonal component $C_v^{\rm diag}(t)$ is the standard velocity autocorrelation function; the 
off-diagonal component $C_v^{\rm off}(t)$ encodes the antisymmetric correlation between the $x$- 
and $y$-velocity components and vanishes identically for any system with symmetric velocity 
response, i.e., whenever time-reversal symmetry holds on the level of the velocity 
statistics~\cite{hargus2021odd,yasuda2022time}. A remark on the 
ensemble is in order. The averages in equations~\eqref{eq:Cdiag_def} 
and~\eqref{eq:Coff_def} are taken over contact
events, with $t_0$ the instant of contact formation, and not over the stationary
state of the bulk suspension. The object we compute is therefore a
\emph{contact-conditioned} velocity autocorrelation function: it is stationary
with respect to the reduced contact dynamics, which is what allows us to set
$t_0=0$, but it differs from the bulk stationary VACF by the distribution of 
contact durations. This is a consequence of the constrained contact assumption 
\ref{ass:A1} that we invoked for analytical tractability. The bulk VACF is 
recovered by averaging the contact-conditioned result over the
contact-duration distribution and adding the free-swimming intervals between
contacts.

Inserting decomposition~\eqref{eq:v_decomp} into the definition of $\mathbf{C}_v(t)$ and recalling 
that the noise contribution is uncorrelated with the state at time zero for $t > 0$, the four 
remaining terms in equation~\eqref{eq:VACF_decomp} separate naturally by their 
physical content
\begin{equation}
 \mathbf{C}_v(t) =
 \langle\mathbf{v}_1^{\rm int}(t)\otimes\mathbf{v}_1^{\rm int}(0)\rangle
 + \langle\mathbf{v}_1^{\rm sw}(t)\otimes\mathbf{v}_1^{\rm sw}(0)\rangle
 + \langle\mathbf{v}_1^{\rm int}(t)\otimes\mathbf{v}_1^{\rm sw}(0)\rangle
 + \langle\mathbf{v}_1^{\rm sw}(t)\otimes\mathbf{v}_1^{\rm int}(0)\rangle.
 \label{eq:VACF_decomp}
\end{equation}
The first and the third term, are the central objects of this study as they 
eitehr encode the interaction-VACF or the interplay between interaction and 
active swimming. The remainder of this work is devoted to their approximation 
under different assumptions and closures, specifically in 
sections~\ref{sec:zeroth_order} and~\ref{sec:first_order}. 
The second term, the swimming-velocity autocorrelation, is a standard 
calculation that is shown below. The remaining third term either vanishes or 
simplifies
under assumption \ref{ass:A2}, which follows from a simple argument. The 
interaction velocity at 
$t=0$ is deterministic in the contact frame, $\mathbf{v}_1^{\rm int}(0) 
= f(\mu_\mathrm{sym},-\mu_\mathrm{odd})^\mathrm{T}$,
which together with the exact relation~\eqref{eq:exact_theta} allows the last 
cross term to be evaluated exactly as
\begin{equation}
 \langle\mathbf{v}_1^{\rm sw}(t)\otimes\mathbf{v}_1^{\rm int}(0)\rangle
 = v_0 f \mathrm{e}^{-D_r t} \langle\hat{\mathbf{e}}(\psi_1(0))\rangle
 \otimes
 \begin{pmatrix}\mu_\mathrm{sym}\\-\mu_\mathrm{odd}\end{pmatrix}.
 \label{eq:ba_result}
\end{equation}
This term vanishes if and only if the mean initial relative orientation 
$\langle\hat{\mathbf{e}}
(\psi_1(0))\rangle = \mathbf{0}$, i.e., $\psi_1(0)$ has no preferred direction 
relative to the line 
of centres at contact, which is the physical content of assumption \ref{ass:A2} 
below. The swimming autocorrelation is a standard 
calculation~\cite{berne2000dynamic, doi1988theory} that yields
\begin{equation}
 \langle\mathbf{v}_1^{\rm sw}(t)\otimes\mathbf{v}_1^{\rm sw}(0)\rangle^\mathrm{diag} 
 = \frac{v_0^2}{2}\mathrm{e}^{-D_r t}\, \mathbf{1}\,.
 \label{eq:bb_result}
\end{equation}
The off-diagonal component of the swimming-VACF vanish because the 
distribution of $\theta_1(t) -
\theta_1(0)$ is symmetric around zero, as we deliberately did not include an 
active torque (as it would occur for circle swimmers \cite{liebchen2022chiral}).

The remaining terms both depend on $\varphi(t)$ and cannot be evaluated without
 solving the 
dynamics of equations~\eqref{eq:Sphi} and \eqref{eq:Stheta}. 
Setting $\varphi(0)=0$, a direct computation leads to
\begin{align}
 \langle\mathbf{v}_1^{\rm int}(t)\cdot\mathbf{v}_1^{\rm int}(0)\rangle &=
 \frac{f^2(\mu_\mathrm{sym}^2+\mu_\mathrm{odd}^2)}{2}\,\mathrm{Re}[M(t)],
 \label{eq:aa_diag}\\
 \langle\mathbf{v}_1^{\rm int}(t)\wedge\mathbf{v}_1^{\rm int}(0)\rangle &=
 -\frac{f^2(\mu_\mathrm{sym}^2+\mu_\mathrm{odd}^2)}{2}\,\mathrm{Im}[M(t)],
 \label{eq:aa_off}\\
 \langle\mathbf{v}_1^{\rm int}(t)\cdot\mathbf{v}_1^{\rm sw}(0)\rangle &=
 \frac{v_0 f}{2}\left(\mu_\mathrm{sym}\,\mathrm{Re}[K(t)]
 +\mu_\mathrm{odd}\,\mathrm{Im}[K(t)]\right),
 \label{eq:ab_diag}\\
 \langle\mathbf{v}_1^{\rm int}(t)\wedge\mathbf{v}_1^{\rm sw}(0)\rangle &=-
 \frac{v_0 f}{2}\left(\mu_\mathrm{sym}\,\mathrm{Im}[K(t)]
 -\mu_\mathrm{odd}\,\mathrm{Re}[K(t)]\right),
 \label{eq:ab_off}
\end{align}
where the two scalar characteristic functions
\begin{align}
 M(t) &= \left\langle \mathrm{e}^{\mathrm{i}\varphi(t)}\right\rangle,
 \label{eq:M_def}\\
 K(t) &= \left\langle \mathrm{e}^{\mathrm{i}\varphi(t)}
 \mathrm{e}^{-\mathrm{i}\psi_1(0)}\right\rangle,
 \label{eq:K_def}
\end{align}
contain the full time dependence of the system. The entire problem of computing the 
VACF tensor therefore reduces to computing $M(t)$ and $K(t)$. Both are
special cases of the general object
$\Phi(t;\,g_0) = \langle\exp(\mathrm{i}\varphi(t))\,g_0\rangle$ for
initial weights $g_0 = 1$ and $g_0 = \exp(-\mathrm{i}\psi_1(0))$, respectively.
We note that $K(0) = \langle\exp(-\mathrm{i}\psi_1(0))\rangle$ vanishes
in the dilute limit where $\psi_1(0)$ is uniformly distributed, but
is generically nonzero.

\subsection{The exact moment hierarchy}
\label{sec:hierarchy}

We derive the equation of motion for the moment generating function
\begin{equation}
 \Phi_{\ell,\mathbf{q}}(t;\,g_0)
 \equiv \left\langle \mathrm{e}^{i(\ell\varphi(t)-q_1\theta_1(t)-q_2\theta_2(t))}\,g_0\right\rangle\,,
 \quad \ell\in\mathbb{Z},\; \mathbf{q}=(q_1,q_2)\in\mathbb{Z}^2\,,
 \label{eq:Phi_def}
\end{equation}
where $g_0$ is a weight function. Our targets $M$ and $K$ correspond to the pairs
$(\ell,\mathbf{q},g_0) = (1,\mathbf{0},1)$ and 
$(1,\mathbf{0},\exp(-\mathrm{i}\psi_1(0)))$, respectively.

Applying It{\^o}'s formula to $\exp(\mathrm{i}\ell\varphi(t))$ using
equation~\eqref{eq:Sphi}, one
finds~\cite{gardiner2009handbook,risken1989fokker}
\begin{equation}
 \mathrm{d}\left(\mathrm{e}^{\mathrm{i}\ell\varphi(t)}\right) = \mathrm{e}^{\mathrm{i}\ell\varphi(t)}\left[
 -\left(\mathrm{i}\ell\omega_c + \frac{2\ell^2 D_t}{\sigma^2}\right)\mathrm{d}t
 + \frac{\mathrm{i}\ell v_0}{\sigma}\sum_{i=1,2}s_i\sin(\theta_i(t)-\varphi(t))\mathrm{d}t
 + \text{noise}
 \right],
 \label{eq:Ito_phi}
\end{equation}
where $s_1=+1$, $s_2=-1$, and the It{\^o} correction $-{2\ell^2 D_t}/{\sigma^2}$ arises from $\xi_\varphi$. Multiplying by
the factors $\exp(-\mathrm{i}(q_1\theta_1(t) + q_2\theta_2(t))g_0$, taking expectations 
and noting that the noise terms vanish under the expectation, one arrives at the hierarchy
\begin{align}
 \frac{\mathrm{d}\Phi_{1,\mathbf{q}}}{\mathrm{d}t}
 &= -(\mathrm{i}\omega_c + \Gamma_{1,\mathbf{q}}) \Phi_{1,\mathbf{q}}
 + \frac{v_0}{2\sigma}\sum_{i=1,2}s_i \left[
\mathrm{e}^{-|\mathbf{q}-\mathbf{e}_i|^2D_rt}\, 
  J_i^{\mathbf{q}}(g_0) - \Phi_{2,\mathbf{q}+\mathbf{e}_i}\right], 
 \label{eq:hierarchy_l1}\\
 \frac{\mathrm{d}\Phi_{\ell,\mathbf{q}}}{\mathrm{d}t}
 &= -(\mathrm{i}\ell\omega_c + \Gamma_{\ell,\mathbf{q}}) \Phi_{\ell,\mathbf{q}}
 + \frac{\ell v_0}{2\sigma}\sum_{i=1,2}s_i \left[\Phi_{\ell-1,\mathbf{q}-\mathbf{e}_i}
 - \Phi_{\ell+1,\mathbf{q}+\mathbf{e}_i}\right], \qquad \ell\geq 2
 \label{eq:hierarchy_l2}
\end{align}
where $\mathbf{e}_1 = (1,0)$ and $\mathbf{e}_2 = (0,1)$, the damping rate at level 
$(\ell,\mathbf{q})$ is
\begin{equation}
 \Gamma_{\ell,\mathbf{q}} = \ell^2 \tau_\mathrm{int}
 + (q_1^2+q_2^2) D_r,
 \label{eq:Gamma_def}
\end{equation}
where $\tau_\mathrm{int}=2D_t/\sigma^2$ is the (inverse) 
interaction-induced timescale that we introduced in equation~\eqref{eq:gamma}. 
The source constants in equation~\eqref{eq:hierarchy_l1} are the 
initial-condition moments
\begin{subequations}
\begin{align}
  J_i^{\mathbf{q}}(g_0) &= \left\langle\mathrm{e}^{-\mathrm{i}\left[ 
    (q_1-\delta_{i,1})\psi_1(0) + (q_2-\delta_{i,2})\psi_2(0)\right]}g_0\right\rangle,\\
   J_i(g_0) &\equiv J_i^{\mathbf{0}}(g_0) = \left\langle\mathrm{e}^{\mathrm{i}\psi_i(0)}
   g_0\right\rangle.
\end{align}
 \label{eq:source_constants}
\end{subequations}

Several structural observations on equations~\eqref{eq:hierarchy_l1} and 
\eqref{eq:hierarchy_l2}
are in order. $(i)$ The source term in equation~\eqref{eq:hierarchy_l1} is 
\emph{exact}. It arises from the downward coupling of level $\ell=1$ to level 
$\ell-1=0$, where $\Phi_{0,\mathbf{q}-\mathbf{e}_i}(t;g_0)=
\langle\exp(-\mathrm{i}[(q_1-\delta_{i,1})\theta_1(t)+(q_2-\delta_{i,2}) 
\theta_2(t)])g_0\rangle$. Since no factor of $\exp(\mathrm{i}\varphi(t))$ 
appears in there and since $\zeta_1$ and $\zeta_2$ are mutually independent, 
the exact relation~\eqref{eq:exact_theta} applies to each angle separately, giving 
$\Phi_{0,\mathbf{q}-\mathbf{e}_i}(t;g_0) = \exp(-|\mathbf{q} - 
\mathbf{e}_i|^2 D_r t)\, J_i^{\mathbf{q}}(g_0)$. Only $\mathbf{q}=\mathbf{0}$ is required 
below, for which $|\mathbf{q} - \mathbf{e}_i|2=1$  and the source reduces to 
$\exp(-D_r t)J_i(g_0)$. $(ii)$ For $\ell\geq 2$, in contrast, 
the downward coupling reaches $\ell-1\geq 1$, where $\exp(\mathrm{i}(\ell-1)\varphi(t))$ is 
present and correlated with $\exp(\mathrm{i}\theta_i(t))$ through the dynamics. The 
relation~\eqref{eq:exact_theta} cannot be applied, no exact source terms arise, and 
the equation at $\ell$ couples to its neighbouring modes at $\ell+1$ and $\ell-1$, thus creating 
a hierarchy. $(iii)$ The damping rate $\Gamma_{\ell,\mathbf{q}}$ grows quadratically in both of 
its translational and rotational-diffusion contributions. The hierarchy, therefore, has the
character of a nearest-neighbour coupling on an infinite one-dimensional lattice in the index 
$\ell$, with site energies $-(\mathrm{i}\ell\omega_c + \Gamma_{\ell,\mathbf{q}})$ and hopping 
amplitudes $\ell v_0/(2\sigma)$ that grow with the level. The increasingly fast damping of
higher-level sites provides the natural small parameter for a perturbative 
truncation of the hierarchy, as we develop in section~\ref{sec:matrix_hierarchy}. 
This lattice structure further will be
identified with the matrix form of a Dyson series in section~\ref{sec:dyson}. $(iv)$ The initial condition for $\Phi_{\ell,\mathbf{q}}$ follows from $\varphi(0) = 0$ as
\begin{equation}
 \Phi_{\ell,\mathbf{q}}(0; g_0) = \left\langle \mathrm{e}^{-\mathrm{i}(
 q_1\psi_1(0)+q_2\psi_2(0))}g_0\right\rangle,
 \label{eq:IC}
\end{equation}
which is determined entirely by the joint distribution $p_0(\psi_1(0),\psi_2(0))$ of initial 
relative orientations.

The structure of the source constants $J_i(g_0)$ and the initial conditions of 
equation~\eqref{eq:IC} depend entirely on $p_0$. We Fourier-expand this 
distribution in the form
\begin{equation}
 p_0(\psi_1(t),\psi_2(t)) = \frac{1}{4\pi^2}\left[1 + \eta\sum_{i=1,2} 
 \left(c_1^{(i)}\mathrm{e}^{-\mathrm{i}\psi_i(t)} + c_1^{(i), *} 
 \mathrm{e}^{\mathrm{i}\psi_i(t)}\right) + \mathcal{O}(\eta^2)\right],
 \label{eq:p0distribution}
\end{equation}
where we introduce the \emph{orientational bias parameter} $\eta\in[0,1]$ that serves as a 
perturbation parameter. $c_1^{(i)} = \langle\exp(\mathrm{i}\psi_j(0))\rangle/\eta$ encodes
the complex-valued mean relative orientation of particle $i$ at contact. Its real part 
$\mathrm{Re}[c_1^{(i)}] =\langle\cos\psi_i(0)\rangle/\eta$ measures the radial
 alignment bias,
and its imaginary part $\mathrm{Im}[c_1^{(i)}] = \langle\sin\psi_i(0)\rangle/\eta$ measures 
the tangential alignment bias. For analytical simplicity, we will work with a simplification 
assumption on $p_0$, which will be progressively relaxed in sections~\ref{sec:dilute_results} 
and~\ref{sec:density}:

\begin{assumption}[Orientational independence]
\label{ass:A2}
The initial relative orientations $\psi_1(0)$ and $\psi_2(0)$ are
statistically independent of each other and of the noise realisation
for $t>0$, and each is uniformly distributed on $[0,2\pi)$, so that
$p_0(\psi_1,\psi_2) = 1/4\pi^2$.
\end{assumption}

Given assumption~\ref{ass:A2}, all nonzero Fourier modes of $p_0$ vanish and 
the source constants in equation \eqref{eq:hierarchy_l1} therefore 
simplify to $J_1(\exp(-\mathrm{i}\psi_1(0))) = 1$ and $J_2(\exp(-\mathrm{i}\psi_1(0))) = 0$, and $J_1(1) = J_2(1) = 0$. Furthermore, all initial
conditions $\Phi_{\ell,\mathbf{q}}(0; g_0)$ with $|\mathbf{q}| > 0$ vanish. 

Before stating the perturbative sheme, we comment on the two small parameters that organise the 
calculation. The first, so far implicit small parameter is the 
\emph{active coupling parameter}
\begin{equation}
\lambda = \frac{v_0}{\sigma},
\end{equation}
which measures the self-propulsion speed relative to the interaction range 
and controls
the coupling strength between the orbital degree of freedom $\varphi(t)$ and the orientation 
degrees of freedom $\theta_i(t)$ in equation~\eqref{eq:Sphi}. It appears naturally as the prefactor 
of the nonlinear coupling term $\sin(\theta_i - \varphi)$ and sets the rate at which the swimming
direction of each particle influences the orbital dynamics during contact. In the 
limit $\lambda \to 0$ the dynamics becomes passive and the hierarchy decouples
 at every level; then, the problem is exactly solvable at zeroth 
order. The dimensionless combination that naturally emerges from the hierarchy
is $\lambda$ divided by the respective damping rate $\Gamma_{\ell, \mathbf{q}}$,
thus serving as a natural expansion parameter. This is detailed in 
section~\ref{sec:matrix_hierarchy}.

The second parameter is the orientational bias $\eta$, which includes two
physically distinct contributions,
\begin{equation}
 \eta = \eta_\mathrm{geo} + \eta_\mathrm{mem}.
 \label{eq:eta_two_parts}
\end{equation}
The first contribution $\eta_\mathrm{geo}$ is \emph{geometric} and encodes that
pairs swimming towards each other collide more frequently than pairs swimming 
away from each other. Translational noise randomises the approach and suppresses 
$\eta_\mathrm{geo}$; we show in appendix~\ref{app:contact_flux}
that in the deterministic, propulsion-dominated regime the geometric bias has an 
upper bound of $ \eta_\mathrm{geo}(c_1^{(1)}-c_1^{(2)}) \leq \pi^2/8 \approx 1.23$.

The second contribution $\eta_\mathrm{mem}$ is the \emph{orientational memory} 
of prior contacts. In a dilute system the time between successive contacts of 
a given particle scales as $t_\mathrm{free}\sim(\phi v_0/\sigma)^{-1}$, where 
$\phi$ is the area fraction. Between contacts the self-propulsion direction 
randomises on the timescale
$1/D_r$, so that the tendency to arrive at the next contact already partially aligned
with or against the new partner survives with weight
$\exp(-D_r t_\mathrm{free})$. In the dilute limit $\phi\to0$ one has
$t_\mathrm{free}\to\infty$ and this memory is fully erased, $\eta_\mathrm{mem}
\to 0$, leaving $\eta\to\eta_\mathrm{geo}$.
At finite density, modelling $t_\mathrm{free} \sim \exp(\phi\lambda)$, the 
surviving memory is of order
\begin{equation}
\eta_\mathrm{mem} = \left\langle\mathrm{e}^{-D_r\, t_{\rm free}} \right\rangle =
\frac{\phi \lambda}{\phi \lambda + D_r} \approx \frac{\phi\lambda}{D_r} \quad \text{for } \phi,\lambda \ll D_r,
\label{eq:eta_scaling}
\end{equation}
which shows that the memory part of the bias is
of order $\phi\lambda$ in the dilute, weakly active regime, so that the total
bias is affine in the area fraction,
\begin{equation}
 \eta(\phi) \simeq \eta_\mathrm{geo} + \frac{\lambda}{D_r}\,\phi
 + \mathcal{O}(\phi^2),
 \label{eq:eta_affine}
\end{equation}
with a nonvanishing intercept set by the collision geometry. The joint
perturbative expansion in $\lambda$ and $\eta$ therefore corresponds to a double
expansion in the active coupling strength and in the bias, of which the memory
part is controlled by the density. Corrections of order
$\lambda^n\eta^m$ are suppressed by $\phi^m$ relative to the leading result only
once $\eta_\mathrm{mem}$ dominates $\eta_\mathrm{geo}$. We emphasise that
$\eta_\mathrm{geo}$ is not a small parameter: in the propulsion-dominated limit
$|\langle\exp(\mathrm{i}\psi_i(0))\rangle| = \pi^2/16 \approx 0.62$ (see appendix 
\ref{app:contact_flux} for details). The first-order treatment in $\eta$ 
that follows is therefore to be understood as an expansion that correctly 
captures which harmonics appear, at which frequencies and with which phases, 
rather than as a quantitatively convergent series in that regime.

\section{Results in the dilute limit}
\label{sec:dilute_results}
 
We now solve the hierarchy in equations~\eqref{eq:hierarchy_l1} and \eqref{eq:hierarchy_l2} under 
assumption~\ref{ass:A2} by expanding systematically in the active coupling parameter $\lambda = 
v_0/\sigma$. From equation~\eqref{eq:Gamma_def}, we see that the fundamental level reads $\Gamma_{1,\mathbf{0}} = \tau_\mathrm{int}$, and the damping
rate at the first excited level is $\Gamma_{2,\mathbf{e}_i} = 4\tau_\mathrm{int} + D_r$.
 
We introduce a formal bookkeeping parameter by replacing $v_0/\sigma \to \lambda$ in 
equations~\eqref{eq:Sphi} and~\eqref{eq:hierarchy_l1} and \eqref{eq:hierarchy_l2}, while keeping 
$\omega_c = 2\mu_\mathrm{odd} f/\sigma$ unchanged, and expand $\Phi_{\ell,\mathbf{q}} = \sum_{n=0}^\infty 
\lambda^n\Phi_{\ell,\mathbf{q}}^{(n)}$. Since every inter-level coupling term carries exactly one 
factor of $\lambda$, at each order $n$ the equation for $\Phi_{\ell,\mathbf{q}}^{(n)}$ reads
\begin{align}
 \frac{\mathrm{d}\Phi_{\ell,\mathbf{q}}^{(n)}}{\mathrm{d}t}
 &= -(\mathrm{i}\ell\omega_c + \Gamma_{\ell,\mathbf{q}})\Phi_{\ell,\mathbf{q}}^{(n)}
 + \frac{1}{2}\sum_{i=1,2}s_i\left[
 \delta_{\ell,1}\,\mathrm{e}^{-D_r t}\,J_i(g_0)\,\delta_{n,1}
 - \Phi_{\ell+1,\mathbf{q}+\mathbf{e}_i}^{(n-1)}
 + \delta_{\ell\geq 2}\,\Phi_{\ell-1,\mathbf{q}-\mathbf{e}_i}^{(n-1)}
 \right],
 \label{eq:hierarchy_order_n}
\end{align}
where $\delta_{\ell,1}$ and $\delta_{\ell\geq 2}$ distinguish the two cases of the exact hierarchy. 
The initial condition at each order is $\Phi_{\ell,\mathbf{q}}^{(n)}(0;g_0) = \Phi_{\ell,\mathbf{q}}
(0;g_0)\,\delta_{n,0}$, i.e., all initial weight sits at zeroth order.
 
Recall that under assumption~\ref{ass:A2} the source constants satisfy 
$J_1(1) = J_2(1) = 0$. Moreover, $J_1(\exp(-\mathrm{i}\psi_1(0))) = 1$, 
$J_2(\exp(-\mathrm{i}\psi_1(0))) = 0$ 
and further enter exclusively at order $\mathcal{O}(\lambda^1)$. 
Furthermore, all initial conditions $\Phi_{\ell,\mathbf{q}}^{(0)}(0;g_0)$ 
with $|\mathbf{q}| > 0$ vanish, since they involve the term 
$\langle\exp(-\mathrm{i}n\psi_i(0))\rangle = 0$ for $n\neq 0$.
These facts, together with equation~\eqref{eq:hierarchy_order_n}, determine the entire expansion.
 
\subsection{Perturbative expansion: Zeroth order---the orbital oscillation}
\label{sec:zeroth_order}
 
At $\mathcal{O}(\lambda^0)$ all coupling terms vanish, and every level decouples, resulting in
\begin{equation}
 \Phi_{\ell,\mathbf{q}}^{(0)}(t;g_0)
 = \Phi_{\ell,\mathbf{q}}(0;g_0)\,
 \mathrm{e}^{-(\mathrm{i}\ell\omega_c + \Gamma_{\ell,\mathbf{q}})t}\,.
 \label{eq:Phi0_solution}
\end{equation}
For $M(t)$, the initial condition $\Phi_{1,\mathbf{0}}(0;1) = 1$ gives $M^{(0)}(t) = 
\exp(-(\mathrm{i}\omega_c + \tau_\mathrm{int})t)$. For $K(t)$, the initial condition $\Phi_{1,\mathbf{0}}
(0;\exp(-\mathrm{i}\psi_1(0))) = \langle\exp(-\mathrm{i}\psi_1(0))\rangle = 0$ under
\ref{ass:A2} gives $K^{(0)}(t) = 0$. Inserting these into equations~\eqref{eq:aa_diag} and \eqref{eq:ab_off}
and recalling equations~\eqref{eq:bb_result} and \eqref{eq:ba_result}, the VACF components at 
$\mathcal{O}(\lambda^0)$ are given by
\begin{align}
 C_v^{\rm diag}(t)
 &= \frac{f^2(\mu_\mathrm{sym}^2+\mu_\mathrm{odd}^2)}{2}\,\cos(\omega_c t)\,\mathrm{e}^{-\tau_\mathrm{int} t}
 + \frac{v_0^2}{2}\,\mathrm{e}^{-D_r t} + \mathcal{O}(\lambda^1)\,
 \label{eq:Cdiag_0}\\ \intertext{and}
 C_v^{\rm off}(t) &= \frac{f^2(\mu_\mathrm{sym}^2+\mu_\mathrm{odd}^2)}{2}\,
 \sin(\omega_c t)\,\mathrm{e}^{-\tau_\mathrm{int} t} + \mathcal{O}(\lambda^1).
 \label{eq:Coff_0}
\end{align}
The diagonal VACF receives two contributions decaying on entirely different timescales: the 
interaction-driven oscillation at rate $\tau_\mathrm{int} = 2D_t/\sigma^2$, which persists even for $v_0 = 0$ 
and encodes the deterministic orbital rotation during contact, and the standard free-swimming
decay at rate $D_r$. The off-diagonal VACF receives only the interaction-driven 
contribution. The check for $\mu_\mathrm{odd}\to 0$ is immediate: 
$\omega_c\to 0$ so $\sin(\omega_c t)\to 0$ and $C_v^{\rm off}\to 0$ identically, 
as required by the absence of time-reversal symmetry breaking.
 
\subsection{Perturbative expansion: First order---the swimming-orbit cross term}
\label{sec:first_order}
 
At $\mathcal{O}(\lambda^1)$, the equation for $M^{(1)}$ is 
driven by $J_i(1) = 0$ and by
$\Phi_{2,\mathbf{e}_i}^{(0)}(t;1) \propto \langle\exp(-\mathrm{i}\psi_i(0))\rangle 
= 0$ under \ref{ass:A2}. With zero source and zero initial condition, 
$M^{(1)}(t) = 0$, so that
$M(t) = \exp(-(\mathrm{i}\omega_c + \tau_\mathrm{int})t) + \mathcal{O}(\lambda^2)$. The equation for 
$K^{(1)}$ is driven by the nonzero source constant $J_1(\exp(-\mathrm{i}\psi_1(0))) = 1$ while
$\Phi_{2,\mathbf{e}_i}^{(0)}(t;\exp(-\mathrm{i}\psi_1(0))) = 0$ under \ref{ass:A2}.
The equation for $K^{(1)}$ therefore satisfies
\begin{equation}
 \frac{\mathrm{d}K^{(1)}}{\mathrm{d}t} = -(\mathrm{i}\omega_c + \tau_\mathrm{int})\,K^{(1)}
 + \frac{v_0}{2\sigma}\,\mathrm{e}^{-D_r t}, \qquad K^{(1)}(0) = 0\,.
 \label{eq:K1_ODE}
\end{equation}
Note that $K^{(1)}$ relaxes at the bare rate $\tau_\mathrm{int}$, as the level-2 
feedback that dresses $\Phi_{1,\mathbf{0}}$ below is absent at this order; its 
effect on $K$ enters the VACF only at $\mathcal{O}(\lambda^3)$.
Solving by variation of constants and imposing the initial condition produces
\begin{equation}
 K^{(1)}(t) = \frac{v_0}{2\sigma\Delta}\left[\mathrm{e}^{-(\mathrm{i}\omega_c + \tau_\mathrm{int})t} - \mathrm{e}^{-D_r t}\right],
 \label{eq:K1_solution}
\end{equation}
where
\begin{equation}
 \Delta = D_r - \tau_\mathrm{int} - \mathrm{i}\omega_c.
 \label{eq:Delta_def}
\end{equation}
The first term in equation~\eqref{eq:K1_solution} oscillates at frequency $\omega_c$ and 
decays at rate $\tau_\mathrm{int}$, i.e., it has the same time dependence as $M^{(0)}$; the second 
term decays monotonically at $D_r$, representing the progressive loss of memory of the 
initial swimming direction $\psi_1(0)$.

\subsection{Full velocity autocorrelation tensor to $O(\lambda^1)$}
\label{sec:full_VACF}
 
Since $M^{(1)} = 0$, $K^{(0)} = 0$, and the term involving equation~\eqref{eq:ba_result} vanishes
under \ref{ass:A2}, the $\mathcal{O}(\lambda^1)$ correction enters only through $K^{(1)}$ in
equations~\eqref{eq:ab_diag} and \eqref{eq:ab_off}. The full VACF components to $O(\lambda^1)$ are 
therefore
\begin{align}
 C_v^{\rm diag}(t) &= \frac{f^2(\mu_\mathrm{sym}^2+\mu_\mathrm{odd}^2)}{2}\cos(\omega_c t) \mathrm{e}^{-\tau_\mathrm{int} t}
 + \frac{v_0^2}{2}\mathrm{e}^{-D_r t} + \frac{v_0 f}{2}\left(\mu_\mathrm{sym}\,\mathrm{Re}[K^{(1)}]
 + \mu_\mathrm{odd}\,\mathrm{Im}[K^{(1)}]\right) + \mathcal{O}(\lambda^2)
 \label{eq:Cdiag_full}\\ \intertext{and}
 C_v^{\rm off}(t)&= \frac{f^2(\mu_\mathrm{sym}^2+\mu_\mathrm{odd}^2)}{2}\sin(\omega_c t) \mathrm{e}^{-\tau_\mathrm{int} t}
 - \frac{v_0 f}{2}\left(\mu_\mathrm{sym}\,\mathrm{Im}[K^{(1)}] - \mu_\mathrm{odd}\,\mathrm{Re}[K^{(1)}]\right)
 + \mathcal{O}(\lambda^2).
 \label{eq:Coff_full}
\end{align}
Using $1/\Delta = (D_r - \tau_\mathrm{int} - \mathrm{i}\omega_c)/|\Delta|^2$ and $|\Delta|^2 = (D_r - \tau_\mathrm{int})^2 
+ \omega_c^2$, allows us to define the phase
\begin{equation}
 \vartheta = \arctan \left(\frac{\mu_\mathrm{sym}\omega_c - \mu_\mathrm{odd}(D_r - \tau_\mathrm{int})}{\mu_\mathrm{sym}(D_r - \tau_\mathrm{int}) + \mu_\mathrm{odd}\omega_c}\right)
 = \arctan\left(\frac{\omega_c}{D_r - \tau_\mathrm{int}}\right) - \arctan(\kappa),
 \label{eq:phi_phase}
\end{equation}
where $\kappa=\mu_\mathrm{odd}/\mu_\mathrm{sym}$ is the odd mobility ratio. 
The phase allows bringing the $\mathcal{O}(\lambda^1)$ contribution into an amplitude-phase form, which reads
\begin{align}
 \frac{v_0 f}{2}\left(\mu_\mathrm{sym}\mathrm{Re}[K^{(1)}]
 +\mu_\mathrm{odd}\mathrm{Im}[K^{(1)}]\right)
 &= \frac{v_0^2 f\sqrt{\mu_\mathrm{sym}^2+\mu_\mathrm{odd}^2}}{4\sigma|\Delta|} 
 \left[\cos(\omega_c t - \vartheta) \mathrm{e}^{-\tau_\mathrm{int} t} 
 - \cos(\vartheta)\mathrm{e}^{-D_r t}\right]
 \label{eq:is_diag_phase}\\ \intertext{and}
 \frac{v_0 f}{2}\left(\mu_\mathrm{sym}\mathrm{Im}[K^{(1)}]
 -\mu_\mathrm{odd}\mathrm{Re}[K^{(1)}]\right)
 &= \frac{v_0^2 f\sqrt{\mu_\mathrm{sym}^2+\mu_\mathrm{odd}^2}}{4\sigma|\Delta|}
 \left[\sin(\omega_c t - \vartheta) \mathrm{e}^{-\tau_\mathrm{int} t} 
 + \sin(\vartheta)\mathrm{e}^{-D_r t}\right].
 \label{eq:is_off_phase}
\end{align}
As $\mu_\mathrm{odd}\to 0$ one has $\omega_c\to 0$, $\kappa\to 0$, and 
hence $\vartheta\to 0$, such that 
$\sin(\omega_c t - \vartheta)\to 0$ and $\sin(\vartheta)\to 0$, and 
eventually the off-diagonal 
contribution in equation~\eqref{eq:is_off_phase} vanishes identically, consistent with the general 
requirement that $C_v^{\rm off} = 0$ in the absence of odd mobility.

\begin{table}[t]
\centering
\small
\setlength{\tabcolsep}{5pt}
\renewcommand{\arraystretch}{1.2}

\begin{tabularx}{\linewidth}{l X X c c c}
\hline
 Physical origin & $C_v^{\rm diag}(t)$ & $C_v^{\rm off}(t)$
 & Decay rate & Order & Equations \\
 \hline
 Orbital rotation & $\cos(\omega_c t)\mathrm{e}^{-\tau_\mathrm{int} t}$ 
 & $\sin(\omega_c t)\mathrm{e}^{-\tau_\mathrm{int} t}$ 
 & $\tau_\mathrm{int}$ & $\mathcal{O}(1)$ & \eqref{eq:Cdiag_0}, \eqref{eq:Coff_0}\\[4pt]
 Free swimming & $\exp(-D_r t)$ & $0$ 
 & $D_r$ & $\mathcal{O}(1)$ & \eqref{eq:Cdiag_0}, \eqref{eq:Coff_0}\\[4pt]
 \makecell[l]{Swim-orbit coupling,\\ oscillatory}
 & $\cos(\omega_c t-\vartheta)\mathrm{e}^{-\tau_\mathrm{int} t}$ 
 & $\sin(\omega_c t-\vartheta)\mathrm{e}^{-\tau_\mathrm{int} t}$
 & $\tau_\mathrm{int}$ & $\mathcal{O}(\lambda)$ & \eqref{eq:Cdiag_full}, \eqref{eq:Coff_full} \\[4pt]
 \makecell[l]{Swim-orbit coupling,\\ memory}
 & $-\cos(\vartheta)\mathrm{e}^{-D_r t}$
 & $\sin(\vartheta)\mathrm{e}^{-D_r t}$
 & $D_r$ & $\mathcal{O}(\lambda)$ & \eqref{eq:Cdiag_full}, \eqref{eq:Coff_full} \\
\hline
\end{tabularx}
\caption{Structure of the diagonal and off-diagonal velocity autocorrelation
 functions to order $\mathcal{O}(\lambda^1)$ under assumption~\ref{ass:A2}.
 All contributions to $C_v^{\rm off}$ are proportional to $\omega_c\propto\mu_\mathrm{odd}$
 and vanish when $\mu_\mathrm{odd} = 0$. Here $\tau_\mathrm{int} = 2D_t/\sigma^2$ and $\vartheta$ is a phase shift, see equation~\eqref{eq:phi_phase}.}
\label{tab:VACF_terms}
\end{table}
 
The results from equations~\eqref{eq:Cdiag_full} till 
\eqref{eq:is_off_phase} allow for a clear physical 
interpretation. First of all, they display a transparent two-timescale 
structure. Every contribution decays either at the contact-geometry rate 
$\tau_\mathrm{int}$ or at the orientational-memory rate $D_r$. Both rates 
govern qualitatively different physics. 
More concretely, the $\mathcal{O}(\lambda^0)$ part of $C_v^{\rm diag}(t)$, given by 
equation~\eqref{eq:Cdiag_0}, consists of two terms; the interaction-driven oscillation in 
$\cos(\omega_c t)\exp(-\tau_\mathrm{int} t)$ encodes the deterministic, odd-mobility induced 
orbital 
rotation during contact: the interaction force drives the two particles around 
each other at 
frequency $\omega_c \propto \mu_\mathrm{odd}$, and the associated velocity 
correlation persists until the
translational noise randomises the contact geometry. The amplitude for this is 
simply the squared 
magnitude of the interaction-driven velocity. Secondly, the free-swimming 
term $(v_0^2/2)\exp(-D_r t)$ is the standard result for a single 
ABP~\cite{berne2000dynamic,doi1988theory}: self-propulsion adds a purely 
exponential contribution that decays at the rotational diffusion rate 
independently of the contact event.
 
The off-diagonal VACF at $\mathcal{O}(\lambda^0)$, given by 
equation~\eqref{eq:Coff_0}, is 
qualitatively different in that it receives no contribution from free swimming:
without active torque, the distribution of angular increments
$\theta_1(t) - \theta_1(0)$ is symmetric around zero and cannot produce the antisymmetric 
correlation $\langle v_x(t)v_y(0) - v_y(t)v_x(0)\rangle$. The entire off-diagonal 
signal at leading
order therefore originates in the orbital rotation driven by odd-mobility, 
and its sign is dictated 
by the sign of $\omega_c$, which in turn reflects the handedness of the odd mobility tensor.
 
\begin{figure}[t]
 \centering
 \includegraphics[width=\linewidth]{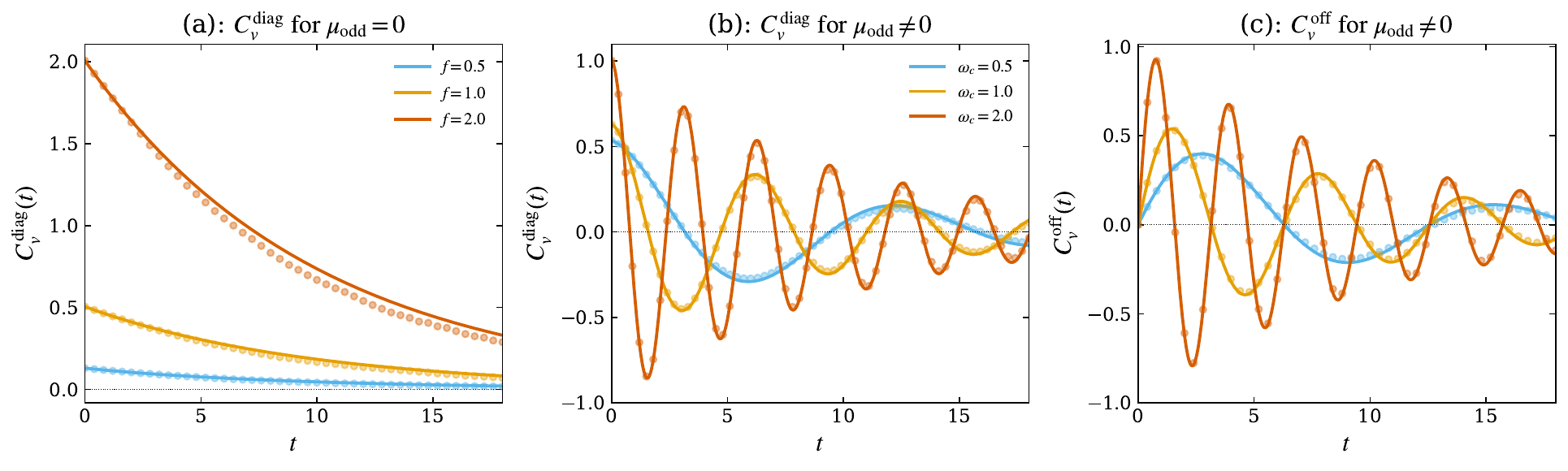}
 \caption{
 Validation of the analytical VACF in the dilute, weakly active regime ($\lambda = 
 v_0/\sigma = 0.10$, $\tau_\mathrm{int} = 2D_t/\sigma^2 = 0.10$, $D_r = 0.50$). (a) diagonal
 VACF $C_v^{\rm diag}(t)$ for the non-chiral case $\mu_\mathrm{odd} = 0$ and three values of the 
 contact force $f = 0.5$, $1.0$, $2.0$. Increasing $f$ enhances the interaction-driven 
 contribution $f^2\mu_\mathrm{sym}^2\,\exp(-\tau_\mathrm{int} t)/2$ relative to the free-swimming term 
 $v_0^2\,\exp(-D_r t)/2$, changing the balance between the two timescales $\tau_\mathrm{int}^{-1}$ and
 $D_r^{-1}$. (b) and (c) $C_v^{\rm diag}(t)$ and the off-diagonal VACF $C_v^{\rm off}
 (t)$ for three values of the orbital frequency $\omega_c = 0.5$, $1.0$, $2.0$ (varying 
 $\mu_\mathrm{odd}$ at fixed $f = 1.0$). The oscillation frequency of both components tracks 
 $\omega_c$ directly, and $C_v^{\rm off}(t) = 0$ identically at $\mu_\mathrm{odd} = 0$. Dashed lines:
 analytical result of equations~\eqref{eq:Cdiag_full} and \eqref{eq:is_off_phase} to 
 $\mathcal{O}(\lambda^1)$, symbols: Brownian dynamics simulations of the contact-frame
 dynamics in equations~\eqref{eq:Sphi} and~\eqref{eq:Stheta} under assumption~\ref{ass:A2}, errors are smaller than symbol size; see 
 appendix~\ref{app:angular_SDE} for details.
 }
 \label{fig:vacf_zeroth}
\end{figure}

The $\mathcal{O}(\lambda^1)$ corrections to both, diagonal and off-diagonal VACF
 (equations~\eqref{eq:is_diag_phase} and \eqref{eq:is_off_phase}), 
 represent the coupling between self-propulsion and the orbital dynamics 
established during contact. They contain two qualitatively distinct contributions; 
the first, decaying at 
rate $\tau_\mathrm{int}$, oscillates at the orbital frequency but with a phase shift $\vartheta$ relative to
the leading-order term. This shift combines the intrinsic phase of the mobility tensor 
($\arctan\kappa$, the angle by which $\boldsymbol{\mu}$ rotates the force response) and a 
dynamical phase $\arctan(\omega_c/(D_r - \tau_\mathrm{int}))$. In the limit $\omega_c\ll |D_r - \tau_\mathrm{int}|$ 
the dynamical phase is small, the correction is nearly in phase with the leading term, and its net 
effect is a shift of the oscillation amplitude. When $\omega_c\sim |D_r - \tau_\mathrm{int}|$, the 
two contributions are out of phase, and their interference modifies the oscillation envelope in a
way that is in principle distinguishable from a simple amplitude change. The second 
term, decaying 
at rate $D_r$, represents the memory of the initial swimming direction $\psi_1(0)$ that was imprinted
on the orbital dynamics at the moment of contact and subsequently erases on the rotational diffusion timescale. The contributions to the two VACF components and their physical
origins are summarised in table~\ref{tab:VACF_terms}.
These analytical results are validated in figure~\ref{fig:vacf_zeroth}. Panel~(a) shows 
$C_v^{\rm diag}(t)$ in the absence of odd mobility for three values of the 
contact force $f$. Panels~(b) and~(c) show the diagonal and 
off-diagonal VACF in the presence of odd mobility and for three values of the 
orbital frequency $\omega_c \propto \mu_\mathrm{odd}$ at $\lambda = 0.10$. The 
$\mathcal{O}(\lambda^1)$ approximation is compared against stochastic 
simulations, for details, see appendix \ref{app:angular_SDE}). We note that 
the oscillation frequency and sign of $C_v^{\rm off}$ track $\omega_c$ and 
the handedness of $\mu_\mathrm{odd}$ directly.

\section{Beyond first order: Dyson resummation and effective orbital damping}
\label{sec:dyson}

The $\mathcal{O}(\lambda^1)$ results of section~\ref{sec:dilute_results} show an orbital oscillation 
decaying purely at the translational-noise rate $\tau_\mathrm{int}$. Physically, however, the 
swimming directions $\theta_i(t)$ fluctuate stochastically, and their noise feeds into the 
$\dot\varphi(t)$-dynamics via equation~\eqref{eq:Sphi}, so one expects an additional damping of the 
orbital angle beyond $\tau_\mathrm{int}$. This contribution is absent at $\mathcal{O}(\lambda^1)$ because, as
shown in section~\ref{sec:first_order}, $M^{(1)} = 0$ under assumption~\ref{ass:A2}: the self-
propulsion noise first enters $M$ at $\mathcal{O}(\lambda^2)$, where the $\ell = 2$ modes feed 
back into the fundamental level. The present section develops the systematic resummation of the 
$\lambda$ series that captures this effect at all orders within a controlled truncation of the 
hierarchy. This resummation follows the structure of the Dyson equation familiar from quantum field 
theory~\cite{peskin2008introduction} or projection-operator methods in nonequilibrium 
statistical mechanics~\cite{zwanzig2001nonequilibrium, grabert1982projection}, 
where the dressed propagator of a slow variable is obtained by integrating out fast variables, which 
appear as a self-energy correction to the free propagator. In our case, the slow variable is 
$\Phi_{1,\mathbf{0}}$ that decays with the rate $\tau_\mathrm{int}$ 
and the fast variables are the 
higher-level modes $\Phi_{\ell,\mathbf{q}}$ with $\ell \geq 2$, which dampen
at the rates 
$\Gamma_{\ell,\mathbf{q}} = \ell^2 \tau_\mathrm{int} + (q_1^2+q_2^2)D_r$, greater than 
$\tau_\mathrm{int}$ for all $\ell \geq 2$.

\subsection{Constructive suppression of higher levels and matrix form of the hierarchy}
\label{sec:matrix_hierarchy}

Before truncating the hierarchy, we establish why higher-level modes are 
progressively suppressed. Consider the mode at level $\ell = 2$ driven by 
$\Phi_{1,\mathbf{0}}$. Specifying for $\Phi_{2,\mathbf{e}_i}$ from 
equation~\eqref{eq:hierarchy_l2}, we find that
\begin{equation}
\frac{\mathrm{d}\Phi_{2,\mathbf{e}_i}}{\mathrm{d}t}
= -(2\mathrm{i}\omega_c + \Gamma_{2,\mathbf{e}_i})\Phi_{2,\mathbf{e}_i}
+\lambda\sum_{j=1,2} s_j\Phi_{1,\mathbf{e}_i-\mathbf{e}_j}
-\lambda\sum_{j=1,2} s_j\Phi_{3,\mathbf{e}_i+\mathbf{e}_j}.
\label{eq:level2_full}
\end{equation}
where $\Gamma_{2,\mathbf{e}_i} = 4\tau_\mathrm{int} + D_r$. In Laplace space, with $\hat f(z) = \int_0^\infty \mathrm{d}t\ f(t)\exp(-zt)$, and if one ignores the level-3 coupling, the solution is
$\hat\Phi_{2,\mathbf{e}_i}(z) \propto \lambda/(z + 2\mathrm{i}\omega_c + \Gamma_{2,\mathbf{e}_i})$. The ratio of the
amplitude of $\Phi_{2,\mathbf{e}_i}$ to that of $\Phi_{1,\mathbf{0}}$ at the 
natural frequency $z_0 = -(\mathrm{i}\omega_c + \tau_\mathrm{int})$ of the fundamental 
mode is therefore
\begin{equation}
 \frac{|\hat\Phi_{2,\mathbf{e}_i}(z_0)|}{|\hat\Phi_{1,\mathbf{0}}(z_0)|} = \frac{\lambda}{\sqrt{(3\tau_\mathrm{int} + D_r)^2 + \omega_c^2}}.
 \label{eq:level_ratio}
\end{equation}
The same estimate applies at every subsequent level: $\Phi_{\ell+1}$ is
suppressed relative to $\Phi_\ell$ by the factor
$\lambda/(\Gamma_{\ell+1} - \Gamma_\ell)$, and since $\Gamma_{\ell,\mathbf{q}}
\propto \ell^2$, this suppression grows with $\ell$. The hierarchy is therefore convergent, with higher levels progressively 
suppressed. We work with the minimal nontrivial truncation and project onto the subspace 
$\{\Phi_{1,\mathbf{0}}, \Phi_{2,\mathbf{e}_1}, \Phi_{2,\mathbf{e}_2}\}$, to capture the leading 
self-energy correction while discarding the level-3 coupling.

The exact hierarchy under assumption~\ref{ass:A2} forms the matrix system
\begin{equation}
 \frac{\mathrm{d}}{\mathrm{d}t} \begin{pmatrix} \Phi_{1,\mathbf{0}} \\ \Phi_{2,\mathbf{e}_1} \\ 
 \Phi_{2,\mathbf{e}_2} \end{pmatrix} = \left[-\mathbf{D}_0 + \lambda\mathbf{V}\right]
 \begin{pmatrix} \Phi_{1,\mathbf{0}} \\ \Phi_{2,\mathbf{e}_1} \\ \Phi_{2,\mathbf{e}_2} \end{pmatrix},
 \label{eq:matrix_system}
\end{equation}
where the free-evolution matrix is $\mathbf{D}_0 = \mathrm{diag}(\mathrm{i}\omega_c + \tau_\mathrm{int}, 
2\mathrm{i}\omega_c + \Gamma_{2,\mathbf{e}_1}, 2\mathrm{i}\omega_c + \Gamma_{2,\mathbf{e}_2})$ and 
the coupling matrix is
\begin{equation}
\mathbf{V} = \begin{pmatrix} 0 & -1/2 & 1/2 \\ 1 & 0 & 0 \\ -1 & 0 & 0 \end{pmatrix}.
 \label{eq:V_matrix}
\end{equation}
Since both particles are identical, $\Gamma_{2,\mathbf{e}_1} = \Gamma_{2,\mathbf{e}_2} = 4\tau_\mathrm{int} + 
D_r$. The propagator $\mathbf{G}(t)$ of system~\eqref{eq:matrix_system}, defined by 
$\mathrm{d}\mathbf{G}/\mathrm{d}t = (-\mathbf{D}_0 + \lambda\mathbf{V})\mathbf{G}$ with 
$\mathbf{G}(0) = \mathbf{1}$, satisfies the Dyson integral 
equation~\cite{peskin2008introduction,zwanzig2001nonequilibrium}
\begin{equation}
 \mathbf{G}(t) = \mathbf{G}_0(t) + \lambda\int_0^t \mathrm{d}s\;\mathbf{G}_0(t-
 s)\,\mathbf{V}\,\mathbf{G}(s),
 \label{eq:Dyson_integral}
\end{equation}
where $\mathbf{G}_0(t) = \exp(-\mathbf{D}_0 t)$. Iterating equation~\eqref{eq:Dyson_integral} in $\lambda$
recovers the perturbative expansion of section~\ref{sec:dilute_results} order by order. This 
language of the Dyson series, however, allows us to solve the problem nonperturbatively (in the 
truncated subspace), which gives rise to the dressed propagator, and eventually the self-energy correction 
to $\Phi_{1,\mathbf{0}}$ that is extracted below.

\subsection{Self-energy and dressed propagator for $\Phi_{1,\mathbf{0}}$}
\label{sec:self_energy}

We integrate out the level-2 modes formally. In Laplace space, the 
system~\eqref{eq:matrix_system} produces
\begin{align}
 (z + \mathrm{i}\omega_c + \tau_\mathrm{int})\hat\Phi_{1,\mathbf{0}}(z) &= 1 + \frac{\lambda}{2}\left(
 \hat\Phi_{2,\mathbf{e}_2}(z) - \hat\Phi_{2,\mathbf{e}_1}(z)\right)
 \label{eq:Laplace_M}\\ \intertext{and}
 (z + 2\mathrm{i}\omega_c + \Gamma_{2,\mathbf{e}_i} \hat\Phi_{2,\mathbf{e}_i}(z) &= 
 s_i\lambda\,\hat\Phi_{1,\mathbf{0}}(z),
 \label{eq:Laplace_P}
\end{align}
where the right-hand side of equation~\eqref{eq:Laplace_M} uses $\Phi_{1,\mathbf{0}}(0;1) = 1$ and the 
right-hand side of equation~\eqref{eq:Laplace_P} uses $\Phi_{2,\mathbf{e}_i}(0;1) = 0$ under 
\ref{ass:A2}. Solving equation~\eqref{eq:Laplace_P} for $\hat\Phi_{2,\mathbf{e}_i}$ and substituting into
equation~\eqref{eq:Laplace_M} gives the scalar Dyson equation for the dressed propagator of 
$\Phi_{1,\mathbf{0}}$,
\begin{equation}
 \hat\Phi_{1,\mathbf{0}}(z) = \frac{1}{z + \mathrm{i}\omega_c + \tau_\mathrm{int} + \Sigma(z)},
 \label{eq:Dyson_scalar}
\end{equation}
where the self-energy is
\begin{equation}
 \Sigma(z) = \frac{\lambda^2}{z + 2\mathrm{i}\omega_c + 4\tau_\mathrm{int} + D_r}.
 \label{eq:self_energy}
\end{equation}
The poles of equation~\eqref{eq:Dyson_scalar} are the solutions of the quadratic equation
\begin{equation}
 (z + \mathrm{i}\omega_c + \tau_\mathrm{int})(z + 2\mathrm{i}\omega_c + 4\tau_\mathrm{int} + D_r)+ \lambda^2 = 0,
 \label{eq:pole_equation}
\end{equation}
which for $\lambda^2 \ll (4\tau_\mathrm{int} + D_r - \tau_\mathrm{int})^2 = (3\tau_\mathrm{int} + D_r)^2$ remain close to the free 
poles $z_0 = -(\mathrm{i}\omega_c + \tau_\mathrm{int})$ and $z_1 = -(2\mathrm{i}\omega_c + 4\tau_\mathrm{int} + D_r)$. 
We note that at the order of truncation considered here the Dyson resummation is
not an approximation: equation~\eqref{eq:pole_equation} is a quadratic form 
whose two roots are the exact eigenvalues of the $2\times2$ generator
$-\mathbf{D}_0+\lambda\mathbf{V}$ restricted to the subspace spanned by
$\Phi_{1,\mathbf{0}}$ and $\Phi_{2,\mathbf{e}_i}$, and the elimination leading to
equation~\eqref{eq:Dyson_scalar} is an exact rearrangement within that subspace.
The resummation is presented in Dyson form here because it generalises like this 
to each order. Extending the present calculation to include $\Phi_{3,\mathbf{q}}$ 
modes would replace the denominator of $\Sigma(z)$ with a similar dressed 
propagator for level 2: the truncation at level $\ell$ corresponds to setting 
the level-$(\ell+1)$ dressed propagator to its free value. The perturbative 
expansion in $\lambda$ thus generates a continued-fraction structure for the 
full dressed propagator, which is the direct analogue of the continued-fraction 
representation of the memory function in the Mori-Zwanzig 
formalism~\cite{zwanzig2001nonequilibrium,mori1965transport}.

\subsection{Connection to the adiabatic approximation}
\label{sec:adiabatic_connection}

The frequency dependence of the self-energy in equation~\eqref{eq:self_energy} can be removed by 
evaluating $\Sigma(z)$ at the pole of the free propagator, $z_0 = -(\mathrm{i}\omega_c + \tau_\mathrm{int})$. 
This is the static approximation to the self-energy, which corresponds to 
setting $\Phi_{2,\mathbf{e}_i}$ to its quasi-stationary value in response to 
$\Phi_{1,\mathbf{0}}$ and thus is equivalent to the 
adiabatic closure of the hierarchy~\cite{berne2000dynamic,
zwanzig2001nonequilibrium,te2023derive,bickmann2022analytical}. The result is
\begin{equation}
 \Sigma(z_0) = \frac{\lambda^2}{D_r + 3\tau_\mathrm{int} + \mathrm{i}\omega_c}.
 \label{eq:self_energy_pole}
\end{equation}
In the limit $D_r + 3\tau_\mathrm{int} \gg \omega_c$, the imaginary part of $\Sigma(z_0)$ is negligible and the adiabatic self-energy is real: $\Sigma(z_0) \approx \lambda^2/(D_r + 3\tau_\mathrm{int}) \equiv D_\varphi^{\rm swim}$, where
\begin{equation}
 D_\varphi^{\rm swim} = \frac{\lambda^2}{D_r + 3\tau_\mathrm{int}} = \frac{v_0^2}{\sigma^2(D_r + 6D_t/\sigma^2)}.
 \label{eq:D_phi_swim}
\end{equation}
This quantity is the effective orbital diffusion generated by self-propulsion noise, which reflects both the rotational diffusion of the swimming directions and the translational-noise contribution. It coincides with the result one would obtain from the Green--Kubo formula~\cite{kubo1957statistical2,zwanzig2001nonequilibrium} applied to the fluctuating torque $\lambda[\sin(\theta_1-\varphi) - \sin(\theta_2-\varphi)]$ in equation~\eqref{eq:Sphi}, confirming the
consistency of the resummation.

For $\omega_c \sim D_r + 3\tau_\mathrm{int}$, however, the full complex self-energy must be retained. Its 
imaginary part $\mathrm{Im}[\Sigma(z_0)] = -\lambda^2 \omega_c/((D_r+3\tau_\mathrm{int})^2 + \omega_c^2)$ 
shifts the oscillation frequency from $\omega_c$ to $\omega_c + 
\mathrm{Im}[\Sigma(z_0)] < \omega_c$, an effect 
absent in the adiabatic approximation. Thus, the Dyson picture allows for a more controlled 
perspective on the truncation of active hydrodynamic hierarchies than the usual adiabatic 
closure~\cite{kalz2024field}. Rather than assuming the fast variables to
adiabatically follow the slow one, it 
treats the coupling between levels exact within the truncated subspace and makes the breakdown of 
the truncation explicit. The dressed propagator in equation~\eqref{eq:Dyson_scalar}
then has two poles rather than 
one, whose separation in the complex plane is set by the coupling strength $\lambda$ and the damping
gap $\sqrt{(3\tau_\mathrm{int}+D_r)^2+\omega_c^2}$. When this gap is large compared to $\lambda$, one pole 
carries nearly all the spectral weight, and the single-mode picture of the adiabatic approximation 
is recovered. When the two are comparable, however, the spectral weight is shared between the two 
modes, and neither can be identified with the free orbital oscillation alone: the system 
undergoes a spectral splitting, and the VACF acquires a structure with two distinct 
frequencies and decay rates. This is precisely the regime where the ratio in 
equation~\eqref{eq:level_ratio} approaches unity, and the adiabatic closure breaks down.

In the adiabatic limit, where $\Phi_{1,\mathbf{0}}(t;1) \approx
\exp(-(\mathrm{i}\omega_c + \tau_\mathrm{int} + D_\varphi^{\rm swim})t)$, equations~\eqref{eq:Cdiag_0} and \eqref{eq:Coff_0} for the diagonal and off-diagonal VACF acquire the following modification
\begin{align}
 C_v^{\rm diag}(t) &= \frac{f^2(\mu_\mathrm{sym}^2+\mu_\mathrm{odd}^2)}{2}\cos(\omega_c t)
  \mathrm{e}^{-(\tau_\mathrm{int} + D_\varphi^{\rm swim})t}+ \frac{v_0^2}{2}\mathrm{e}^{-D_r t} 
  + \mathcal{O}(\lambda^3)
 \label{eq:Cdiag_dressed}\\ \intertext{and}
 C_v^{\rm off}(t) &= \frac{f^2(\mu_\mathrm{sym}^2+\mu_\mathrm{odd}^2)}{2}\sin(\omega_c t)
  \mathrm{e}^{-(\tau_\mathrm{int} + D_\varphi^{\rm swim})t} + \mathcal{O}(\lambda^3).
 \label{eq:Coff_dressed}
\end{align}
The key physical consequence of the adiabatic approximation  at leading order 
in $\lambda^2$ therefore is that only the damping changes, yet the oscillation 
frequency $\omega_c$ is not rescaled. That is in contrast to the physical 
intuition formulated at the beginning of this section. It is, however, a 
consequence of the diluteness assumption \ref{ass:A2}: the symmetric 
broadening of the envelope by $D_\varphi^{\rm swim}$ is the only effect of the
self-propulsion noise when the contact orientations are uncorrelated with the 
geometry. A second, qualitatively distinct consequence of the dressing 
concerns the long-time behaviour of the VACF. The swim-orbit cross-term in 
equations~\eqref{eq:Cdiag_full} and \eqref{eq:Coff_full}, though of 
$\mathcal{O}(\lambda^1)$ and therefore smaller than the dressed term at short 
times, decays at the slower rate $\tau_\mathrm{int}$ rather than $\tau_\mathrm{int} + 
D_\varphi^{\rm swim}$. The two contributions, therefore, cross over at the time
\begin{equation}
 t^* = \frac{1}{D_\varphi^{\rm swim}}
 \ln\frac{A_{ii}}{A_{is}}
 = \frac{D_r + 3\tau_\mathrm{int}}{\lambda^2}
 \ln\frac{2f\sigma\sqrt{\mu_\mathrm{sym}^2+\mu_\mathrm{odd}^2}\,|\Delta|}{v_0^2}
 \label{eq:t_crossover}
\end{equation}
where $A_{ii} = f^2(\mu_\mathrm{sym}^2+\mu_\mathrm{odd}^2)/2$ and $A_{is} = 
v_0^2 f (\mu_\mathrm{sym}^2+\mu_\mathrm{odd}^2)^{1/2}/ 
(4\sigma|\Delta|)$ are the amplitudes of the $\langle \mathbf{v}_1^{\rm int}(t)
\wedge\mathbf{v}_1^{\rm int}(0)\rangle$ and $\langle \mathbf{v}_1^{\rm int}(t)
\wedge\mathbf{v}_1^{\rm sw}(0)\rangle$ contributions, respectively. Beyond 
$t^*$ the long-time envelope of $C_v^{\rm off}$ decays at the slower rate 
$\tau_\mathrm{int}$ rather than $\tau_\mathrm{int} + D_\varphi^{\rm swim}$, and the dressed 
$\mathcal{O}(\lambda^0)$ theory of 
equations~\eqref{eq:Cdiag_dressed} and \eqref{eq:Coff_dressed}
 progressively underestimates the signal.  

\begin{figure}[t]
 \centering
 \includegraphics[width=\linewidth]{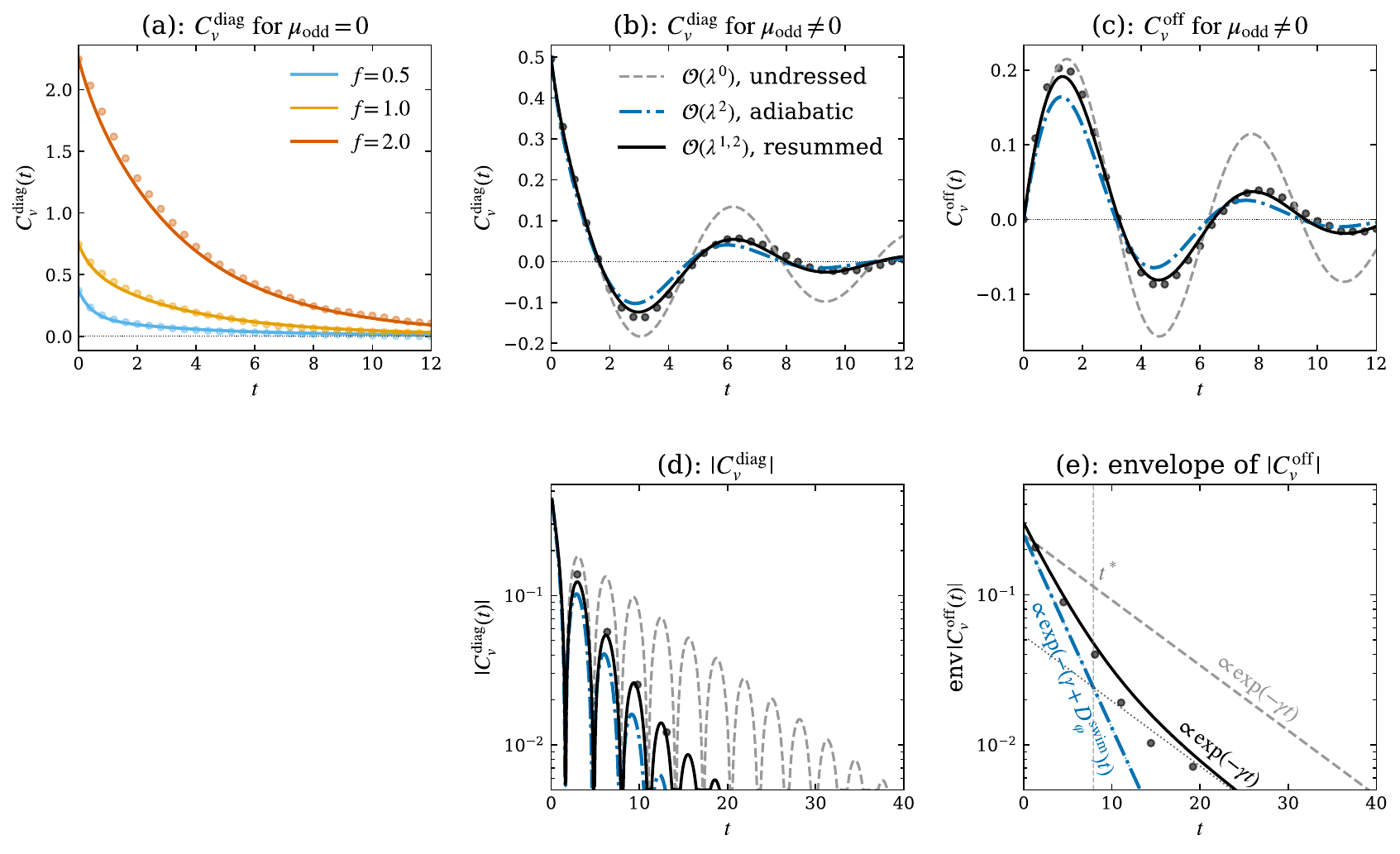}
 \caption{
 Dyson resummation and frequency shift in the moderate-activity regime ($\lambda 
 = 0.70$, $D_r = 2.20$, $\tau_\mathrm{int} = 0.10$, such that $D_\varphi^{\rm swim} = 
 \lambda^2/(D_r+3\tau_\mathrm{int}) = 0.196$, cf. equation~\eqref{eq:D_phi_swim}, and the ratio that 
 justifies truncating the hierarchy, cf. equation~\eqref{eq:level_ratio}, 
 $\lambda/\sqrt{(3\tau_\mathrm{int}+D_r)^2+\omega_c^2} \approx 0.25$ is less than $D_\varphi^{\rm 
 swim}$). (a) $C_v^{\rm diag}(t)$ for $\mu_\mathrm{odd} = 0$ and three values of $f$; the theory
 (the dressed $\mathcal{O}(\lambda^0)$ result, equation~\eqref{eq:Cdiag_dressed}) compares 
 well against Brownian dynamics simulation, errors are smaller than symbol size; 
 see appendix~\ref{app:angular_SDE} for details. (b) and (c) comparison of 
 $C_v^{\rm diag}(t)$ and $C_v^{\rm off}(t)$ for $\mu_\mathrm{odd} = 1.0$, $\omega_c = 1.0$, $f = 0.5$ 
 against three levels of theory: the undressed $\mathcal{O}(\lambda^0)$ result (dashed; 
 equations~\eqref{eq:Cdiag_0} and \eqref{eq:Coff_0}), the adiabatically dressed 
 $\mathcal{O}(\lambda^0)$ result (dashed-dotted; equations~\eqref{eq:Cdiag_dressed} and
 \eqref{eq:Coff_dressed}), and the dressed $\mathcal{O}(\lambda^1)$ result (full line; 
 equations~\eqref{eq:Cdiag_full} and \eqref{eq:is_off_phase}). The latter further 
 uses the shifted oscillation frequency $\omega_{\rm eff} = \omega_c + 
 \mathrm{Im}[\Sigma(z_0)]$, which is a direct consequence of 
 equation~\eqref{eq:self_energy_pole}. (d) and (e) $|C_v^{\rm diag}(t)|$ and the 
 analytic envelope of $C_v^{\rm off}(t)$ on a logarithmic scale (see 
 appendix~\ref{app:angular_SDE} for details), extended to $t = 40$; scatter points are the local maxima of the simulation. In (e), the dotted asymptotes mark the long-term 
 asymptotics of the envelopes as predicted by the respective levels of approximation: 
 $\mathcal{O}(\lambda^0)$, undressed: $\propto \exp(-\tau_\mathrm{int} t)$, $\mathcal{O}
 (\lambda^1)$, short-time asymptote dominated by the dressed term: 
 $\propto \exp(-(\tau_\mathrm{int}+D_\varphi^{\rm swim}) t)$, and the long-time asymptote 
 dominated by the full undressed swim-orbit tail $\propto \exp(- \tau_\mathrm{int} t)$, dominant
 at times beyond the crossover time $t^*\approx 8$ (cf. equation~\eqref{eq:t_crossover}).}
 \label{fig:vacf_dyson}
\end{figure}

Figure~\ref{fig:vacf_dyson} validates the Dyson resummation at $\lambda = 0.70$ 
against 
Brownian dynamics simulations of equations~\eqref{eq:Sphi} and \eqref{eq:Stheta}; see 
appendix~\ref{app:angular_SDE} for simulation details. Panel~(a) shows $C_v^{\rm diag}(t)$ for 
$\mu_\mathrm{odd} = 0$ and three values of $f$, confirming that the dressed $\mathcal{O}(\lambda^0)$ 
theory of equation~\eqref{eq:Cdiag_dressed} correctly captures the two-timescale structure also at 
moderate activity. Panels~(b) and~(c) display $C_v^{\rm diag}(t)$ and $C_v^{\rm off}(t)$ for 
$\mu_\mathrm{odd} = 1.0$, $\omega_c = 1.0$, and $f = 0.5$ against three levels of theory. The undressed 
$\mathcal{O}(\lambda^0)$ result of equations~\eqref{eq:Cdiag_0} and \eqref{eq:Coff_0} oscillates at the 
bare frequency $\omega_c$ and decays at rate $\tau_\mathrm{int} = 0.10$, visibly too slowly. The 
adiabatically dressed $\mathcal{O}(\lambda^0)$ result of equations~\eqref{eq:Cdiag_dressed} 
and
\eqref{eq:Coff_dressed} correctly captures the enhanced decay at rate $\tau_\mathrm{int} + D_\varphi^{\rm
swim} = 0.296$, reducing the envelope by the expected factor of 3 relative to the 
undressed result, but retains $\omega_c$ since the adiabatic approximation discards 
$\mathrm{Im}[\Sigma(z_0)]$ by construction. The full dressed result at $\mathcal{O}
(\lambda^{1})$, combining Eqs~\eqref{eq:Cdiag_full} and \eqref{eq:is_off_phase} with the 
shifted frequency $\omega_{\rm eff} = \omega_c + \mathrm{Im}[\Sigma(z_0)] \approx 0.932 
\omega_c$ from equation~\eqref{eq:self_energy_pole}, provides the best agreement with the 
simulations in both amplitude and phase. 

Panels~(d) and~(e) extend the comparison to $t=40$ on a logarithmic scale. Panel~(d) shows 
$|C_v^{\rm diag}(t)|$ directly and panel~(e) shows the smooth analytic envelope of $C_v^{\rm
off}(t)$, constructed from equation~\eqref{eq:app_envelope} in appendix~\ref{app:angular_SDE}.
The dotted asymptotes mark the short-time $\propto\exp(-(\tau_\mathrm{int} + 
D_\varphi^{\rm swim})t)$ and long-time $\propto\exp(-\tau_\mathrm{int} t)$ asymptotes
of the dressed $\mathcal{O}(\lambda^{1})$ result, that highlight the relevance of 
the dressed leading-order term and the undresses swim-orbit tail, respectively.
 Beyond the crossover time
$t^* \approx 8$ from equation~\eqref{eq:t_crossover}, the swim-orbit correction, 
which decays only at a rate $\tau_\mathrm{int}$, overtakes the dressed envelope and the 
two slopes become distinguishable. 
The simulations agree very well with the $\mathcal{O}(\lambda^{1})$, demonstrating that the
swim-orbit correction at $\mathcal{O}(\lambda^1)$ is not merely a short-time perturbative 
refinement, but the dominant contribution to the long-time signal.

\section{Beyond the dilute limit: orientational bias and density corrections}
\label{sec:density}

The results of sections~\ref{sec:dilute_results} and~\ref{sec:dyson} were derived under 
assumption~\ref{ass:A2}, which sets all nonzero Fourier modes of the initial relative 
orientation distribution $p_0$ in equation~\eqref{eq:p0distribution} to zero. As argued in 
section~\ref{sec:hierarchy}, this assumption is controlled by 
the approach geometry and at finite density the orientational memory of prior 
contacts generates a 
nonzero orientational bias $\eta\sim\mathcal{O}(\phi\lambda)$, together quantified by the first 
Fourier mode $c_1^{(i)} = \langle\exp( \mathrm{i} \psi_i(0))\rangle/\eta$ of 
$p_0$ in equation~\eqref{eq:p0distribution}. We 
now relax \ref{ass:A2} and work to first order in $\eta$, independently of the order in
$\lambda$.

To first order in $\eta$, the source constants of equation~\eqref{eq:source_constants} become
\begin{align}
 J_i(1) &= \eta c_1^{(i)}, \qquad \mathrm{for}\ i=1,2 
 \label{eq:J_M_A2prime}\\
 J_1(\exp(-\mathrm{i}\psi_1(0))) &= 1, 
\label{eq:J_K_J1_A2prime} \\ \intertext{and}
 J_2(\exp(-\mathrm{i}\psi_1(0))) &= \eta\langle\mathrm{e}^{\mathrm{i}(\psi_2(0)-\psi_1(0))}\rangle.
 \label{eq:J_K_J2_A2prime}
\end{align}
Note that $J_1(\exp(-\mathrm{i}\psi_1(0))) = 1$ is exact and unchanged from
\ref{ass:A2}, and the cross-correlation $\langle\exp(\mathrm{i}(\psi_2(0)-\psi_1(0)))\rangle 
\sim \mathcal{O}(\eta)$ if the two cells are marginally uncorrelated at contact. 
The cross-correlation term in equation~\eqref{eq:J_K_J2_A2prime} is thus 
of order $\eta^2$, which is neglected 
together with higher Fourier modes of $p_0$ throughout this section. As a result, the $K^{(1)}$-equation remains unchanged at this order. Furthermore, the initial 
conditions of the level-2 modes acquire nonzero values,
\begin{equation}
 \Phi_{2,\mathbf{e}_i}(0;1) = \langle\exp(-\mathrm{i}\psi_i(0))\rangle = 
 \eta c_1^{(i), *}.
 \label{eq:IC_A2prime}
\end{equation}

\subsection{The modified Dyson equation}
\label{sec:modified_dyson}

The central structural observation is that relaxing \ref{ass:A2} does not alter the propagator:
the matrix $-\mathbf{D}_0 + \lambda\mathbf{V}$ and therefore the self-energy $\Sigma(z)$ of 
equation~\eqref{eq:self_energy} remain unchanged. What changes are the source terms that drive the Dyson
equation~\eqref{eq:Dyson_integral}. In Laplace space, equations~\eqref{eq:Laplace_M} and 
\eqref{eq:Laplace_P} acquire inhomogeneous right-hand sides from the modified initial conditions
and source constants. For $\Phi_{1,\mathbf{0}}(t;1)$ the modified Laplace equations read
\begin{align}
 (z + \mathrm{i}\omega_c + \tau_\mathrm{int})\hat\Phi_{1,\mathbf{0}}(z)&= 1 + \frac{\lambda}{2}\left(
 \hat\Phi_{2,\mathbf{e}_2}(z) - \hat\Phi_{2,\mathbf{e}_1}(z)\right) + \frac{\eta\lambda}
 {2}\frac{c_1^{(1)}-c_1^{(2)}}{z+D_r}
 \label{eq:Laplace_M_density}\\ \intertext{and}
 (z + 2\mathrm{i}\omega_c + \Gamma_{2,\mathbf{e}_i}) \hat\Phi_{2,\mathbf{e}_i}(z) &= 
 \eta(c_1^{(i)})^* + s_i\lambda\hat\Phi_{1,\mathbf{0}}(z).
 \label{eq:Laplace_P_density}
\end{align}
Solving equation~\eqref{eq:Laplace_P_density} for $\hat\Phi_{2,\mathbf{e}_i}$ and substituting into 
equation~\eqref{eq:Laplace_M_density} gives the modified scalar Dyson equation
\begin{equation}
 \hat\Phi_{1,\mathbf{0}}(z)
 = \frac{1 + \mathcal{S}(z)}{z + \mathrm{i}\omega_c + \tau_\mathrm{int} + \Sigma(z)}\,,
 \label{eq:Dyson_density}
\end{equation}
where $\Sigma(z)$ is the unmodified self-energy of equation~\eqref{eq:self_energy} and the source function
\begin{equation}
 \mathcal{S}(z) = \frac{\eta\lambda}{2}\left[\frac{c_1^{(1)}-c_1^{(2)}}{z+D_r}- 
 \frac{c_1^{(1),*}-c_1^{(2),*}}{z + 2\mathrm{i}\omega_c + \Gamma_{2,\mathbf{e}_i}}\right]
 \label{eq:source_function}
\end{equation}
collects all $\eta$-driven contributions. The structure of equation~\eqref{eq:Dyson_density} makes 
the advantage of the Dyson formalism explicit: the corrections enter exclusively through
the numerator $1 + \mathcal{S}(z)$, where each pole of $\mathcal{S}(z)$ generates a new 
contribution to $\Phi_{1,\mathbf{0}}(t;1)$ at the corresponding frequency, while the 
denominator, the dressed propagator, is unchanged. The first pole of $\mathcal{S}(z)$, at 
$z = -D_r$, generates a contribution decaying at $D_r$ from the orientational memory of the 
self-propulsion direction at contact. The second, at $z = -(2\mathrm{i}\omega_c + 
\Gamma_{2,\mathbf{e}_i})$, generates a contribution oscillating at $2\omega_c$ and decaying at 
$\Gamma_{2,\mathbf{e}_i} = 4\tau_\mathrm{int} + D_r$. 

Inverting equation~\eqref{eq:Dyson_density} within the adiabatic approximation for the self-energy, 
i.e., $\Sigma(z)\approx D_\varphi^{\rm swim}$ as in section~\ref{sec:adiabatic_connection}, the 
correction to $\Phi_{1,\mathbf{0}}(t;1)$ is
\begin{align}
 \Phi_{1,\mathbf{0}}^{(\eta)}(t;1) &= \frac{\eta\lambda(c_1^{(1)}-c_1^{(2)})}{2\Delta}
 \left[\mathrm{e}^{-(\mathrm{i}\omega_c+\tau_\mathrm{int}+D_\varphi^{\rm swim})t}- \mathrm{e}^{-D_r t}\right]
 \nonumber\\
 &\quad + \frac{\eta\lambda c_1^{(1),*} - c_1^{(2),*}}{2\Delta_2}
 \left[ \mathrm{e}^{-(2\mathrm{i} \omega_c+\Gamma_{2,\mathbf{e}_i})t}- \mathrm{e}^{-(\mathrm{i}\omega_c +\tau_\mathrm{int}+D_\varphi^{\rm swim})t}\right],
 \label{eq:M_density_solution}
\end{align}
where $\Delta = D_r - \tau_\mathrm{int} - \mathrm{i}\omega_c$ as before and $\Delta_2 = 3\tau_\mathrm{int} + D_r + 
\mathrm{i}\omega_c$. The first line of equation~\eqref{eq:M_density_solution} has the same two-term
structure as $K^{(1)}(t)$ in equation~\eqref{eq:K1_solution}: a modified fundamental oscillation 
decaying at $\tau_\mathrm{int} + D_\varphi^{\rm swim}$ and a memory term decaying at $D_r$. The second line is the second harmonic that oscillates at $2\omega_c$ with decay rate $\Gamma_{2,\mathbf{e}_i}$.

\subsection{Second harmonic in the velocity autocorrelation tensor}
\label{sec:second_harmonic}

We now assemble the complete VACF components to $\mathcal{O}(\lambda^1)$, and $\mathcal{O}
(\lambda^2, \eta\lambda)$, where the latter terms are under the adiabatic 
closure. Inserting
$\Phi_{1,\mathbf{0}}(t;1) = M^{(0)}(t) + \Phi_{1,\mathbf{0}}^{(\eta)}(t;1)$ with the dressed 
$M^{(0)}$ from equation~\eqref{eq:Cdiag_dressed}, and the $K^{(1)}$ result from 
equation~\eqref{eq:K1_solution}, into equations~\eqref{eq:aa_diag} and \eqref{eq:ab_off}, the full diagonal
and off-diagonal VACF reads
\begin{align}
 C_v^{\rm diag}(t) &=\frac{f^2(\mu_\mathrm{sym}^2+\mu_\mathrm{odd}^2)}{2}\cos(\omega_c t) \mathrm{e}^{-
 (\tau_\mathrm{int}+D_\varphi^{\rm swim})t} + \frac{v_0^2}{2}\mathrm{e}^{-D_r t}\nonumber\\
 &\quad + \frac{v_0^2 f\sqrt{\mu_\mathrm{sym}^2+\mu_\mathrm{odd}^2}}{4\sigma|\Delta|}\left[\cos(\omega_c t - 
 \vartheta)\mathrm{e}^{-\tau_\mathrm{int} t}-\cos(\vartheta)\mathrm{e}^{-D_r t}\right]\nonumber\\
 &\quad + \frac{f^2(\mu_\mathrm{sym}^2+\mu_\mathrm{odd}^2)}{4}|\mathcal{C}_\eta| 
 \left[\cos(\omega_c t - 
 \vartheta_\eta)\mathrm{e}^{-(\tau_\mathrm{int}+D_\varphi^{\rm swim})t}-\cos(\vartheta_\eta)\mathrm{e}^{-
 D_r t}\right]\nonumber\\
 &\quad + \frac{f^2(\mu_\mathrm{sym}^2+\mu_\mathrm{odd}^2)}{4}|\mathcal{C}_{2\omega}|
 \left[\cos(2\omega_c t-\vartheta_{2\omega}) \mathrm{e}^{-\Gamma_2 t} 
- \cos(\omega_c t-\vartheta_{2\omega})\mathrm{e}^{-( 
  \tau_\mathrm{int}+D_\varphi^{\rm swim})t}\right] \nonumber\\
 &\quad + \mathcal{O}(\lambda^3,\eta^2, \lambda^2\eta)
 \label{eq:Cdiag_full_final}
\end{align}
and
\begin{align}
 C_v^{\rm off}(t) &= \frac{f^2(\mu_\mathrm{sym}^2+\mu_\mathrm{odd}^2)}{2}\sin(\omega_c t)\mathrm{e}^{-
 (\tau_\mathrm{int}+D_\varphi^{\rm swim})t}\nonumber\\
 &\quad + \frac{v_0^2 f\sqrt{\mu_\mathrm{sym}^2+\mu_\mathrm{odd}^2}}{4\sigma|\Delta|}\left[\sin(\omega_c t - 
 \vartheta)\mathrm{e}^{-\tau_\mathrm{int} t}+\sin(\vartheta)\mathrm{e}^{-D_r t}\right]\nonumber\\
 &\quad +\frac{f^2(\mu_\mathrm{sym}^2+\mu_\mathrm{odd}^2)}{4}|\mathcal{C}_\eta|
 \left[\sin(\omega_c t - 
 \vartheta_\eta) \mathrm{e}^{-(\tau_\mathrm{int}+D_\varphi^{\rm swim})t}+\sin(\vartheta_\eta)
 \mathrm{e}^{-D_r t}\right]\nonumber\\
 &\quad + \frac{f^2(\mu_\mathrm{sym}^2+\mu_\mathrm{odd}^2)}{4}|\mathcal{C}_{2\omega}|
 \left[\sin(2\omega_c t - \vartheta_{2\omega})\mathrm{e}^{-\Gamma_2 t}
- \sin(\omega_c t-\vartheta_{2\omega})\mathrm{e}^{-( 
  \tau_\mathrm{int}+D_\varphi^{\rm swim})t}\right]
 \nonumber\\
 &\quad + \mathcal{O}(\lambda^3,\eta^2, \lambda^2\eta)\,
 \label{eq:Coff_full_final}
\end{align}
where the phase $\vartheta$ is given by equation~\eqref{eq:phi_phase}, the 
$\eta$-correction amplitude and phase are
\begin{equation}
 \mathcal{C}_\eta = \eta\lambda\frac{c_1^{(1)}-c_1^{(2)}}{\Delta},\qquad
 \vartheta_\eta = \arg\!\left[\frac{c_1^{(1)}-c_1^{(2)}}{\Delta}\right],
 \label{eq:C_eta}
\end{equation}
and the second-harmonic amplitude and phase are
\begin{equation}
 \mathcal{C}_{2\omega} = \eta\lambda\frac{c_1^{(1),*}-c_1^{(2),*}}{\Delta_2}, \qquad
 \vartheta_{2\omega} = \arg\!\left[\frac{c_1^{(1),*}-c_1^{(2),*}}
 {\Delta_2}\right].
 \label{eq:H_phase}
\end{equation}

Equations~\eqref{eq:Cdiag_full_final} and \eqref{eq:Coff_full_final} constitute the main result
of this paper. Reading from top to bottom, each pair of lines in the two expressions represents a
distinct physical mechanism: the dressed orbital oscillation from the odd-mobility-driven 
contact dynamics (first line), the swim-orbit coupling between self-propulsion and the orbital 
motion (second line), the modification of the fundamental oscillation encoding 
approach geometry and memory effects via finite $\phi$ (third line), and the second harmonic at $2\omega_c$ 
signalling the breakdown of the dilute-limit assumption (fourth line). All contributions to
$C_v^{\rm off}(t)$ vanish when $\mu_\mathrm{odd} = 0$, since $\omega_c$, $\vartheta$, $\vartheta_\eta$ and 
$\vartheta_{2\omega}$ all vanish simultaneously. The second harmonic additionally requires 
$\eta\neq 0$, i.e., knowledge about the approach geometry: it is suppressed at 
low density and grows as 
$\phi\lambda^2$ with increasing density, providing a possible experimental probe of the 
orientational correlations built up by repeated contacts. 
Another reading of equations \eqref{eq:Cdiag_full_final} and 
\eqref{eq:Coff_full_final} is that each bracket pairs an oscillating
contribution with the companion term fixed by the initial condition, so that
every correction vanishes at $t=0$ individually. In particular
$C_v^{\rm off}(0)=0$, as required: the equal-time velocity correlation
$\langle v_\alpha v_\beta\rangle$ is symmetric, so its antisymmetric part
vanishes identically, and independently of $p_0$.
The results of this section are 
summarised together with those of sections~\ref{sec:dilute_results} and~\ref{sec:dyson} in
table~\ref{tab:full_VACF}, which collects all contributions to the two VACF components, their 
time dependences, amplitudes and the order in $\lambda$ and $\eta$ at which they appear.

A comment on the bookkeeping is in order here. The parameter
$\lambda = v_0/\sigma$ organises the \emph{coupling} between the orbital and
orientational sectors of the hierarchy, and we use it to truncate the 
perturbative scheme. It is
not, however, a bookkeeping device for every occurrence of the swimming speed:
the free-swimming contribution $v_0^2\mathrm{exp}(-D_r t/2)$ in
equation~\eqref{eq:Cdiag_full_final} is the local part of
$\langle\mathbf{v}_1^{\rm sw}(t)\cdot\mathbf{v}_1^{\rm sw}(0)\rangle$ and never
enters the hierarchy, so it carries no power of $\lambda$. Conversely, the 
interference terms carry one power of $v_0$
from the velocity decomposition~\eqref{eq:v_decomp} and one from $\lambda$ inside
$K^{(1)}$. The order labels $\mathcal{O}(\lambda^n\eta^m)$ quoted in
table~\ref{tab:full_VACF} therefore count powers of the \emph{coupling}, and are
not in general the total power of $v_0$ carried by a term. Rescaling
$K^{(1)}\to K^{(1)}/\lambda$ to absorb the coupling into the amplitudes leaves
equations~\eqref{eq:Cdiag_full_final} and~\eqref{eq:Coff_full_final} unchanged.

\begin{figure}[t]
 \centering
 \includegraphics[width=\linewidth]{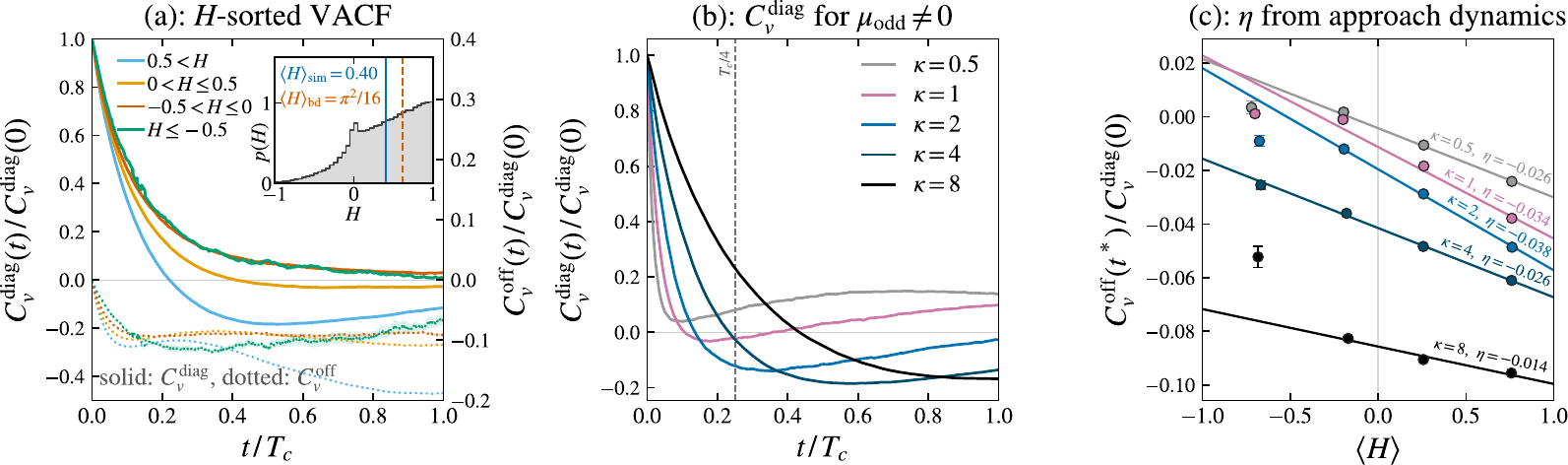}
 \caption{Contact-resolved Brownian dynamics simulations of an
 isolated pair ($N=2$) with odd mobility, testing the orientational-bias
 corrections of equations~\eqref{eq:Cdiag_full_final}
 and~\eqref{eq:Coff_full_final} at $\mathcal{O}(\eta\lambda)$.
 Contacts are classified by their respective approach (the geometric factor of
 equation~\eqref{eq:C_eta}: $H = -(c_1^{(1)}-c_1^{(2)})/2$; for details see 
 appendix~\ref{app:contact_flux}, equation~\eqref{eq:H_def}).
 (a) VACF for the four approach classes (``head-on'': $0.5 < H \leq 1$, 
 ``approaching'': $0 < H \leq 0.5$, ``departing'': $-0.5 < H \leq 0$, 
 ``following'':  $-1 \leq H \leq -0.5$) at $\kappa = 5$: $C_v^{\rm diag}(t)/
 C_v^{\rm diag}(0)$ (solid, left axis) and $C_v^{\rm off}(t)/C_v^{\rm diag}(0)$
 (dotted, right axis) against lag time in units of the orbital period $T_c = 
 2\pi\sigma/(2\mu_\mathrm{odd} \langle|f|\rangle)$, with $\langle|f|\rangle$ 
 the measured mean contact force. $C_v^{\rm off}$ is ordered by $H$, 
 becoming monotonically more negative as $H$ increases, consistent with 
 equation~\eqref{eq:C_eta}. Inset: distribution of $H$ over all events,
 with the measured mean $\langle
 H\rangle_\mathrm{sim}$ against the upper bound $\langle
 H\rangle_\mathrm{bd} = \pi^2/16$ (see appendix~\ref{app:contact_flux}).
 (b) $C_v^{\rm diag}(t)/C_v^{\rm diag}(0)$ for $\kappa=\mu_\mathrm{odd}/
\mu_\mathrm{sym}\in\{0.5,1,2,4,8\}$ on
 the same rescaled lag-time axis. The dashed line marks $T_c/4$, where
 a zero-crossing of the VACF is expected from the contact-conditioned model.
 (c) Odd correlation at a fixed short lag $t_\mathrm{lag}$ against the mean approach
 parameter $\langle H\rangle$ of each class, for the same $\kappa$. From the 
 linear relation (compare equation~\eqref{eq:C_eta}) $\eta\lambda$ can be 
 extracted from the slope and the intercept allows extracting 
 $-\omega_c t_\mathrm{lag} \propto \kappa$. Simulation details and  parameters are
 given in appendix~\ref{app:two_body_sim}, error bars and bands are standard 
 errors over independent seeds.}
 \label{fig:vacf_twobody}
\end{figure}

The physical content of the difference $c_1^{(1)} - c_1^{(2)}$ and hence that of both the amplitudes 
$|\mathcal{C}_\eta|$, $|\mathcal{C}_{2\omega}|$ and the phases $\vartheta_\eta$, 
$\vartheta_{2\omega}$ in equations \eqref{eq:C_eta} and \eqref{eq:H_phase} becomes transparent when specific approach geometries are considered 
in the contact frame: To make this explicit, consider the contact frame with $\hat{\mathbf{n}} = 
\hat{\mathbf{x}}$ and specifically that particle 1 sits at $\hat{\mathbf{x}}$ 
relative to particle 2, see again figure~\ref{fig:contact_geometry}. For a \emph{head-on approach}, particle 1 swims toward particle 2 ($\psi_1(0) = 
\pi$) and particle 2 swims toward particle 1 ($\psi_2(0) = 0$), giving $c_1^{(1)} - c_1^{(2)} = 
\mathrm{e}^{\mathrm{i}\pi} - \mathrm{e}^{0} = -2$, which is purely real and maximal in 
magnitude: the density corrections are strongest, and both phases receive no geometric 
contribution, being entirely set by the dynamics through $\Delta$ and $\Delta_2$. For 
\emph{co-swimming} (both particles swimming in the same direction, $\psi_1(0) = \psi_2(0)$), or 
any geometry in which both cells carry identical orientational memory, $c_1^{(1)} - c_1^{(2)} =
0$ and all approach geometry corrections vanish identically. For a \emph{mixed approach}, where one cell 
swims radially ($c_1^{(1)}$ real) and the other tangentially ($c_1^{(2)}$ purely imaginary), the 
difference is complex, contributing both a real (smaller in magnitude than the head-on case) and
an imaginary part (shifting both phases away from their purely dynamical values) with 
$|c_1^{(1)} - c_1^{(2)}| \leq |c_1^{(1)}| + |c_1^{(2)}| \leq 2$ and equality only in the head-on
case. The head-on interaction thus simultaneously maximises all density correction amplitudes 
and minimises the geometric contribution to the phases.
 
Finally, it is instructive to identify the parameter regimes in which each contribution 
dominates and to connect the second harmonic to a directly measurable observable. The three 
relevant timescales are the contact-geometry rate $\tau_\mathrm{int}^{-1} = \sigma^2/(2D_t)$, 
the rotational diffusion rate $D_r^{-1}$, and the level-2 damping rate
 $\Gamma_2^{-1} = (4\tau_\mathrm{int}+D_r)^{-1}$, which satisfies $\Gamma_2^{-1} < 
 \tau_\mathrm{int}^{-1}$ whenever $D_r < 3 \times 2D_t/\sigma^2$, i.e., in the common 
 regime where translational noise dominates rotational diffusion at the 
 scale of the particle diameter. The second harmonic, decaying at $\Gamma_2$, 
 is therefore generically shorter-lived than the fundamental, decaying at 
 $\tau_\mathrm{int} + D_\varphi^\mathrm{swim} \approx \tau_\mathrm{int}$. In the time domain, the 
 second harmonic is most clearly visible at short lags $t \ll \Gamma_2^{-1}$, 
 where it contributes comparably to the fundamental provided 
 $|\mathcal{C}_{2\omega}| \sim |\eta\lambda/\Delta_2|$ is not too small. At 
 intermediate lags $\Gamma_2^{-1} \ll t \ll \tau_\mathrm{int}^{-1}$ the second harmonic 
 has decayed, and only the fundamental oscillation survives. At long lags 
 $t \gg \tau_\mathrm{int}^{-1}$, both orbital contributions have decayed, and only the 
 rotational-memory terms at rate $D_r$ remain, which carry information about 
 the approach geometry through $\vartheta_\eta$. The power spectrum 
 $\tilde C_v^{\rm off}(\omega) = \mathrm{Re}\int_0^\infty\mathrm{d}t\ 
 C_v^{\rm off}(t)\exp(\mathrm{i}\omega t)$ is the cleanest observable for 
 distinguishing the two harmonics, since it separates them by frequency rather 
 than by timescale. The fundamental generates a Lorentzian peak at 
 $\omega = \omega_c$ with half-width $\tau_\mathrm{int} + D_\varphi$, and the second 
 harmonic generates a Lorentzian peak at $\omega = 2\omega_c$ with the larger 
 half-width $\Gamma_2 = 4\tau_\mathrm{int} + D_r$. The amplitude ratio of the two peaks 
 in $|\hat C_v^{\rm off}(\omega)|$ is
\begin{equation}
 \frac{|\tilde C_v^{\rm off}(2\omega_c)|}{|\tilde C_v^{\rm off}(\omega_c)|}
 \sim \frac{|\mathcal{C}_{2\omega}|(\tau_\mathrm{int}+D_\varphi^\mathrm{swim})}{\Gamma_2}
 \sim \frac{\eta\lambda(\tau_\mathrm{int}+D_\varphi^\mathrm{swim})}{2|\Delta_2|\,\Gamma_2},
 \label{eq:harmonic_ratio}
\end{equation}
which grows linearly with
the orientational bias $\eta$. Due to equation~\eqref{eq:eta_affine} 
the ratio is therefore \emph{affine} in the area fraction, 
$|\tilde C_v^{\rm off}(2\omega_c)|/|\tilde C_v^{\rm off}(\omega_c)| \simeq 
\mathcal{A}(\eta_\mathrm{geo} + \lambda\phi/D_r)$, where $\mathcal{A} 
= \lambda(\tau_\mathrm{int}+D_\varphi^\mathrm{swim})/(2|\Delta_2|\,\Gamma_2)$. The 
amplitude ratio thus has a nonvanishing intercept, giving access to 
$\eta_\mathrm{geo}$ and the slope measures the memory contribution 
$\eta_\mathrm{mem} \simeq \lambda \phi/D_r$ via the 
density dependence. Apart from that, $\eta_\mathrm{geo}$ 
further allows accessing the collision geometry; which, in the first-order 
$\mathcal{O}(\eta)$ treatment, is bounded by the upper limit
$\eta_\mathrm{geo}(c_1^{(1)}-c_1^{(2)}) = -\pi^2/8$, see appendix \ref{app:contact_flux}.

\begin{table}[t]
\centering
\small
\setlength{\tabcolsep}{5pt}
\renewcommand{\arraystretch}{1.2}

\begin{tabularx}{\linewidth}{l X X c c c}
  \hline
 Physical origin & $C_v^{\rm diag}(t) \propto $ & $C_v^{\rm off}(t) \propto $
 & Decay rate & Order & Equations\\
 \hline
 \makecell[l]{Orbital rotation \\ (dressed)}
 & $\cos(\omega_c t)\,\mathrm{e}^{-(\tau_\mathrm{int}+D_\varphi^{\rm swim})t}$
 & $\sin(\omega_c t)\,\mathrm{e}^{-(\tau_\mathrm{int}+D_\varphi^{\rm swim})t}$
 & $\tau_\mathrm{int}+D_\varphi^{\rm swim}$
 & $\mathcal{O}(\lambda^2)$
 & \eqref{eq:Cdiag_dressed}, \eqref{eq:Coff_dressed} \\[4pt]
 Free swimming
 & $(v_0^2/2)\,\mathrm{e}^{-D_r t}$ & $0$
 & $D_r$ & $\mathcal{O}(1)$ 
 &\eqref{eq:Cdiag_0}, \eqref{eq:Coff_0} \\[4pt]
 \makecell[l]{Swim-orbit, \\ oscillatory}
 & $\cos(\omega_c t-\vartheta) \mathrm{e}^{-\tau_\mathrm{int} t}$
 & $\sin(\omega_c t-\vartheta) \mathrm{e}^{-\tau_\mathrm{int} t}$
 & $\tau_\mathrm{int}$ & $\mathcal{O}(\lambda)$ 
 &\eqref{eq:is_diag_phase}, \eqref{eq:is_off_phase} \\[4pt]
 \makecell[l]{Swim-orbit,\\ memory}
 & $-\cos(\vartheta)\,\mathrm{e}^{-D_r t}$
 & $\sin(\vartheta)\,\mathrm{e}^{-D_r t}$
 & $D_r$ & $\mathcal{O}(\lambda)$ 
 &\eqref{eq:is_diag_phase}, \eqref{eq:is_off_phase} \\[4pt]
 \makecell[l]{Density,\\ oscillatory}
 & $\begin{array}{l}|\mathcal{C}_\eta|\cos(\omega_c t-\vartheta_\eta) \\
 \times\mathrm{e}^{-(\tau_\mathrm{int}+D_\varphi^{\rm swim})t}\end{array}$
 & $\begin{array}{l}|\mathcal{C}_\eta|\sin(\omega_c t-\vartheta_\eta)\\ 
 \times\mathrm{e}^{-(\tau_\mathrm{int}+D_\varphi^{\rm swim})t}\end{array}$
 & $\tau_\mathrm{int}+D_\varphi^{\rm swim}$
 & $\mathcal{O}(\eta\lambda)$ 
 &\eqref{eq:Cdiag_full_final}, \eqref{eq:Coff_full_final} \\[4pt]
 \makecell[l]{Density,\\ memory}
 & $-|\mathcal{C}_\eta|\cos(\vartheta_\eta)\,\mathrm{e}^{-D_r t}$
 & $|\mathcal{C}_\eta|\sin(\vartheta_\eta)\,\mathrm{e}^{-D_r t}$
 & $D_r$ & $\mathcal{O}(\eta\lambda)$ 
 &\eqref{eq:Cdiag_full_final}, \eqref{eq:Coff_full_final}\\[4pt]
 Second harmonic
 & $\begin{array}{l}|\mathcal{C}_{2\omega}|[\cos(2\omega_c t-\vartheta_{2\omega})
 \\ \times \mathrm{e}^{-\Gamma_2 t} - \cos(\omega_c t-\vartheta_{2\omega}) \\
\times \mathrm{e}^{-(\tau_\mathrm{int}+D_\varphi^{\rm swim})t}]\end{array}$
 & $\begin{array}{l} |\mathcal{C}_{2\omega}|\sin(2\omega_c t-\vartheta_{2\omega}) \\
 \times \mathrm{e}^{-\Gamma_2 t} - \sin(\omega_c t-\vartheta_{2\omega}) \\
\times \mathrm{e}^{-(\tau_\mathrm{int}+D_\varphi^{\rm swim})t}]\end{array}$
 & $\Gamma_2$ & $\mathcal{O}(\eta\lambda)$ 
 &\eqref{eq:Cdiag_full_final}, \eqref{eq:Coff_full_final} \\
 \hline
\end{tabularx}
\caption{
 Complete structure of $C_v^{\rm diag}(t)$ and $C_v^{\rm off}(t)$ to orders 
 $\mathcal{O}(\lambda^1, \lambda^2,\eta\lambda)$, respectively,  under the adiabatic approximation.
 Here $\tau_\mathrm{int} = 2D_t/\sigma^2$, $\Gamma_2 = 4\tau_\mathrm{int} + D_r$, and $D_\varphi^{\rm swim}$ is given 
 by equation~\eqref{eq:D_phi_swim}. All contributions to $C_v^{\rm off}$ vanish when $\mu_\mathrm{odd} = 0$. 
 The second harmonic requires both $\mu_\mathrm{odd}\neq 0$ and $\eta\neq 0$}
\label{tab:full_VACF}
\end{table}

In figure~\ref{fig:vacf_twobody} we test the
$\mathcal{O}(\eta\lambda)$ structure of
equations~\eqref{eq:Cdiag_full_final} and~\eqref{eq:Coff_full_final}
against contact-resolved Brownian dynamics of a pair of interacting 
particles. We resolve four approach classes in terms of the ``head-on-ness'' 
parameter $H$ which is related to the 
first Fourier mode of equation \eqref{eq:p0distribution} as $H = -(c_1^{(1)}-c_1^{(2)})/2$ and 
introduced for classification simplicity: we classify events as ``head-on'' 
for  $0.5 < H \leq 1$,  ``approaching'' for $0 < H \leq 0.5$, ``departing'' 
for $-0.5 < H \leq 0$, and ``following'' for  $-1 \leq H \leq -0.5$. In panel~(a), we show the 
(contact-conditioned) VACF for the four approach
classes, the odd component is ordered by the approach parameter and becomes 
monotonically more negative as $H$ increases, consistent with equation~\eqref{eq:C_eta}. The inset compares the measured distribution of
$\langle H\rangle$ against the upper bound $\langle H\rangle_\mathrm{bd} = \pi^2/16$ showing that contacts are 
strongly biased towards head-on geometries. For details, also on the two-body 
simulation and parameters see appendix~\ref{app:contact_flux}. In panel (b), we 
show the VACF for ``head-on''-events for different $\kappa=\mu_\mathrm{odd}/
\mu_\mathrm{sym}\in\{0.5, 1, 2, 4,8\}$ 
as a function of rescaled lag-time $t/T_c$, where $T_c = 2\pi\sigma/ 
(2\mu_\mathrm{odd}\langle|f|\rangle)$ and $\langle|f|\rangle$ is the mean 
interaction force measured from the contact statistics. In the idealisation of
assumption \ref{ass:A1} (contact-conditioning), the VACF-curves should all 
collapse with their first zero-crossing at $T_c/4$, which is true near $ \kappa
\approx 4$. For smaller kappa, we expect the orbiting phenomenon to be too 
weak, for higher kappa a dephasing might go beyond the central assumption 
\ref{ass:A1}. Panel~(c) makes the geometric content of $\mathcal{C}_\eta$, 
equation \eqref{eq:C_eta}, quantitative: the odd correlation at
a fixed short lag ($t_\mathrm{lag} = 0.02$ in units of $\sigma/v_0$) is linear in $\langle H\rangle$ for every $\kappa$, with a
slope proportional to $\eta\lambda$ and a class-independent offset
$-\omega_c t_\mathrm{lag}$ that grows in proportion to $\kappa$. The latter 
provides a second, independent determination of $\omega_c$ that does not 
require fitting the VACF envelope. We conclude that there are at least three independent consistency 
checks for the fundamental oscillation frequency $\omega_c = 
2\mu_\mathrm{odd} f/\sigma$ and thus the odd mobility: (i) the collapse of the
rescaled VACF across $\mu_\mathrm{odd}$, (ii) the class-independent offset of
the geometric relation in figure~\ref{fig:vacf_twobody}(c), and (iii), the peak of the 
second harmonic. We stress, however, that the density dependence
of the second harmonic peak is a prediction that requires many-particle
simulations: the simulations of figure~\ref{fig:vacf_twobody} are for an 
isolated pair and therefore only fix $\eta_\mathrm{geo}$.

\section{Discussion}
\label{sec:discussion}

We derived the velocity autocorrelation tensor $\mathbf{C}_v(t) =
C_v^{\rm diag}(t)\mathbf{1} + C_v^{\rm off}(t)\boldsymbol{\epsilon}$ for two
interacting active Brownian particles with transverse interaction forces, 
mediated via with an odd (antisymmetric) mobility tensor $\boldsymbol{\mu} = 
\mu_\mathrm{sym}\mathbf{1} + \mu_\mathrm{odd}\boldsymbol{\epsilon}$ from first principles. 
The key analytical task arises from the coupling of self-propulsion $v_0 
\hat{\mathbf{e}}(\theta_i(t))$ along the direction $\hat{\mathbf{e}}(\theta_i(t))$
of particle $i$ and the direction of particle-particle interactions with 
relative angle $\varphi(t)$. We restrict the analysis to the 
two-particle problem in the contact frame dynamics with constant 
assumed interaction strength $f$ on a typical length scale $\sigma$. Odd mobility introduces the
rate $\omega_c = 2\mu_\mathrm{odd} f/\sigma$ at which the interaction force drives a 
transverse, orbital rotation of the particle pair during contact, even in the 
complete absence of an active torque. This rotation generates a
finite off-diagonal VACF $C_v^{\rm off}(t) \neq 0$, a thought-to-be signature of 
active chiral particles, but for particles that are individually
non-chiral. Starting from an exact moment hierarchy for the characteristic function
$\Phi_{\ell,\mathbf{q}}(t;g_0) = \langle \exp(\mathrm{i}(\ell\varphi(t) - 
q_1\theta_1(t) - q_2\theta_2(t))\,g_0\rangle$, where $\ell, q_1, q_2 
\in\mathbb{Z}$ and $g_0$ is a 
weight function, we solved the hierarchy in three successive approximation
levels. At zeroth order in the self-propulsion coupling $\lambda = v_0/\sigma$,
in section~\ref{sec:zeroth_order}, we showed that both VACF components exhibit 
a two-timescale structure: an orbital oscillation 
at $\omega_c$ decaying at the translational-noise rate $\tau_\mathrm{int} = 2D_t/\sigma^2$, 
and a standard free-swimming decay at the rotational diffusion rate $D_r$. 
In section~\ref{sec:first_order}, we showed that at first order in $\lambda$, 
a swim-orbit cross-term and a phase shift to 
the orbital oscillation appear which introduce a memory tail that decays at the slower 
rate $D_r$. A Dyson resummation of the hierarchy, as detailed in 
section~\ref{sec:dyson}, then yields the
dressed orbital propagator, which allows for a systematic extraction of the 
adiabatic limit as shown in section~\ref{sec:adiabatic_connection}. This limit
yields the effective orbital diffusion coefficient
$D_\varphi^{\rm swim} = \lambda^2/(D_r + 3\tau_\mathrm{int})$ and a frequency shift. 
Finally, relaxing the dilute-limit assumption
to a finite area fraction $\phi$, in section~\ref{sec:density} we introduced an 
that can stem either from geometric or density mediated memory effects, $\eta = 
\eta_\mathrm{geo} + \eta_\mathrm{mem} \approx \eta_\mathrm{geo} + \lambda\phi/D_r$.
These biased contact events manifest theselves in a second 
harmonic at $2\omega_c$ in the power spectrum $|\tilde{C}_v^{\rm off}(\omega)|$.
The analytical predictions were corroborated by Brownian
dynamics simulations of the two-body contact-frame dynamics and, for the
orientational-bias corrections at $\mathcal{O}(\eta\lambda)$, by
contact-resolved simulations of an interacting pair.

The clean separation of every contribution to $\mathbf{C}_v(t)$ into one of 
two decay channels, via the interaction rate $\tau_\mathrm{int}$ or the orientational rate 
$D_r$ was a direct consequence of the hard-contact assumption, which freezes the 
relative radial dynamics $r(t) = \sigma$ and thereby renders the interaction 
force constant. Further, we did not assume a coupling between the orientation 
equations, as it would be possible for aligning or Vicsek-like interactions 
\cite{vicsek1995novel}. 
As soon as the constant force assumption is relaxed to a soft potential, 
$f(r(t))$ will vary along the contact trajectory, and the orbital mode $\Phi_{1,0}$ 
will accumulate a distribution of phase contributions $\omega_c(r)\,\mathrm{d}t$, 
such that the spectral peak at $\omega_c$ will broaden into a distribution 
even at order $\mathcal{O}(\lambda^0)$. Viewing it differently, the clean
two-timescale separation therefore provides a necessary condition for identifying
effectively stiff contact dynamics: if both VACF components simultaneously exhibit a
single oscillation frequency and a clearly separated slow exponential tail, the
underlying contact is stiff. 
Interestingly, this condition is also what limits the 
observability of the orbital oscillation itself: In the force-dominated limit the
contact-frame equations lead to $\mathrm{d}\varphi/\mathrm{d}r = -\kappa/r$, in
which $f(r)$ cancels, so each contact accumulates a fixed orbital phase
$\kappa\ln(r_{\max}/r_{\min})$ irrespective of how it is traversed. That
phase is not, however, the phase that survives the ensemble average, because
the VACF is a function of lag time and not of $r$: the rate at which the
phase is accumulated is $\omega_c = 2\mu_\mathrm{odd} f/\sigma$, and for
self-propelled particles $f$ is the instantaneous propulsion component along
the contact normal, which varies strongly from one contact to
the next. Resolving the second harmonic at $2\omega_c$ therefore requires 
conditioning the correlation function on the contact force, as it is the case 
in optically locked (orbiting) colloidal experiments, as for example in 
Ref.~\cite{modin2023hydrodynamic}. We leave a comparison for future work.

The adiabatic closure, identified as a limit in 
section~\ref{sec:adiabatic_connection}, sets the level-2 modes $\Phi_{2,\mathbf{e}_i}$ to their
quasi-stationary values in response to the fundamental mode $\Phi_{1,0}$, is the
standard route to a dressed propagator in active-matter
hierarchies~\cite{bertin2006boltzmann,ihle2011kinetic,cates2013active,
te2023derive}. Within this approximation, we can derive the effective diffusion 
coefficient $D_\varphi^{\rm swim}$ and the enhanced decay rate 
$\tau_\mathrm{int} + D_\varphi^{\rm swim}$, that alternatively would be accessible via a
Green-Kubo approach treating the interaction-contribution as a fluctuating torque.
With the Dyson resummation developed in Sec.~\ref{sec:dyson}, we went
beyond this picture, and allowed for a systematic approach, delivering at least
three concrete perspectives. First, it makes the truncation error explicit: the 
small parameter of equation~\eqref{eq:level_ratio} allows for a systematic extension
of the truncated subspace, which would result in the
self-energy denominator with a continued-fraction structure, analogously to 
what one finds in the Mori-Zwanzig projection scheme \cite{grabert1982projection, 
zwanzig2001nonequilibrium}.
Second, the complex self-energy $\Sigma(z_0) = \lambda^2/(D_r + 3\tau_\mathrm{int} + 
\mathrm{i}\omega_c)$ generates a frequency renormalisation that is entirely 
invisible to the adiabatic closure but sensitive to odd mobility; the pair
rotates slower under self-propulsion noise than the bare contact force
predicts. Third, when the coupling $\lambda$ is comparable to the spectral gap
$\sqrt{(3\tau_\mathrm{int} + D_r)^2 + \omega_c^2}$, the dressed propagator develops two poles of
comparable weight, and the orbital VACF acquires a beating structure with two distinct
frequencies and decay rates, marking the complete breakdown of the single-mode picture.
To our knowledge, the only previous instance of an analogous Dyson resummation in an
active-matter hierarchy is the work of Kurzthaler et 
\textit{al}.~\cite{kurzthaler2017intermediate},
in which a similar ladder structure in the orientational Fourier modes of a Brownian
circle swimmer was closed by resummation of the coupling to high-order modes. The two
problems are, however, genuinely distinct: the ladder there runs in the orientational
index and the coupling originates in trajectory curvature, whereas here it runs in the
orbital index $\ell$ and is driven by the interaction force.

The past few years have seen an increasing interest in deriving field theories for
interacting chiral and odd active particles from their microscopic
dynamics~\cite{sese2021phase, markovich2021odd, bickmann2022analytical, 
kalz2024field, marconi2026emerging,caprini2026modeling}. The moment hierarchy
of Sec.~\ref{sec:model} has the same lattice structure in the index $\ell$ that
appears in the hydrodynamic mode expansion of the one-body Fokker-Planck equation
in these theories, and its adiabatic closure is structurally identical to the closures
employed there. Recent work by Burekovi{\'c} et \textit{al.} \cite{burekovic2026active},
however, has demonstrated that such closures can 
fail quantitatively when higher (hydrodynamic) modes carry significant spectral 
weight precisely the regime identified here by the 
condition of validity for closing the Dyson resummation. The approach, that we
have suggested here, thus provides an alternative picture with a physically 
interpretable truncation in terms of the spectral content
of the dressed propagator which poles capture the relevance of the 
dynamics of individual physical modes. Further, the Dyson picture also allows 
for a natural continuation of this work into the many-body regime; the two-body 
result could be naturally embedded as the collision kernel in a kinetic 
description of a finite density-suspension. Such an attempt would naturally 
connect to the symmetry-based hydrodynamic theories~\cite{banerjee2017odd,
markovich2019chiral, han2021fluctuating}
and the recent kinetic-theory and hydrodynamic derivations that achieve this for
granular-spinner models~\cite{markovich2025chiral, 
digregorio2025phase, jiao2026mesoscale}.

On the experimental side, our framework provides three self-consistent observables.
First, the oscillation frequency $\omega_c$ extracted from the spectral peak of
$|\tilde{C}_v^{\rm off}(\omega)|$ can, in principle, be cross-checked against the second-harmonic peak
at $2\omega_c$, and independently verified from the tangential-to-radial relative
velocity ratio during contact events, which equals $\kappa = \mu_\mathrm{odd}/\mu_\mathrm{sym}$ exactly in
the force-dominated limit.
Second, the peak amplitude ratio
$|\tilde{C}_v^{\rm off}(2\omega_c)|/|\tilde{C}_v^{\rm off}(\omega_c)| \propto \phi$
provides a density-dependent measure of the orientational bias $\eta$ that does not
require resolving individual contact events. Third, the crossover time $t^*$ of
equation~\eqref{eq:t_crossover} separates two distinct slopes in the 
semilogarithmic VACF envelope and is in principle detectable from trajectory 
data via change-point methods of the kind
developed for anomalous-diffusion trajectories~\cite{seckler2024change,
munoz2025quantitative}. The most immediate physical context for these 
predictions is the class of experimentally accessible systems in which orbital 
pair dynamics has already been observed: suspensions of magnetically driven 
colloidal rollers~\cite{soni2019odd,massana2021arrested,mecke2023simultaneous,
nelson2025topological}, 
active spinner lattices~\cite{bililign2022motile, vyas2026two}, and macroscopic 
chiral granular systems~\cite{scholz2018rotating,yang2020robust}. In all of 
these, the hallmark signature of the two-body mechanism derived here, a finite, 
oscillating off-diagonal VACF (present or absent for isolated particles) should
be directly measurable from velocity time series. We note that our work 
demonstrates that an off-diagonal signal does not imply single-particle chirality,
yet can be generalised to the cases of particles that show an 
active chirality already on the single-particle level. The
same diagnostic applies to the biological context that motivated this work: 
Preliminary experiments on \textit{Dictyostelium discoideum} 
amoeba indicate precisely this phenomenology, with a vanishing 
off-diagonal VACF for 
non-interacting cells and a finite, oscillating signal that develops during 
interaction events, consistent with an interaction-induced odd-mobility 
mechanism rather than single-particle chirality; a detailed account of these 
measurements will be presented in a forthcoming companion study.
Whether similar interaction-induced off-diagonal VACFs arise in other motile cell
systems, where cell-cell contact forces are known to be asymmetric and where chiral
collective behaviour has been reported in many-body 
settings~\cite{diluzio2005escherichia, huang2005symmetry, tee2015cellular, 
hashimura2019collective, hayakawa2020polar}, remains
an open and experimentally accessible question, one that the analytical framework
developed here is well-placed to address.

\section*{Acknowledgements}

E. K. and R. M. 
acknowledge support by the Deutsche Forschungsgemeinschaft (grants No. SPP 2332 - 
492009952, ME 1535/22-1, and No. 318763901 within the CRC 1294 
``Data Assimilation'', project B10). F. T. and C. S. acknowledge support by 
the Deutsche Forschungsgemeinschaft through SPP 2332 -492009952, SE 1801/5-01 
and the Volkswagen Foundation through the Initiative “Life?”, Az. 96733. \\

\section*{Data availability statement}
The data that support the findings of this study, together
with the simulation and analysis code that generated them, are openly
available in reference \cite{zenodo2026vacf}. The Brownian dynamics integrator was developed jointly
with the authors of reference~\cite{muzzeddu2025self}, where an 
earlier version of it was used.\\

\appendix

\section{The contact-conditioned orientation distribution}
\label{app:contact_flux}

Assumption~\ref{ass:A2} postulates that the relative orientations at the
beginning of a contact event are uniformly distributed. Here we show that a
uniform distribution of orientations in the \emph{bulk} does not imply a
uniform distribution at \emph{contact}, and we evaluate the resulting bias in
closed form.

Consider a pair of particles approaching each other before contact. In the
contact frame of section~\ref{sec:model}, with
$\hat{\mathbf{r}}$ pointing from particle $2$ to particle $1$ and
$\psi_i = \theta_i - \varphi$, the separation evolves freely as
\begin{equation}
 \dot r = v_0\left[\cos\psi_1 - \cos\psi_2\right] + \sqrt{4D_t}\,\xi_r(t),
 \label{eq:rdot_free}
\end{equation}
where $\xi_r$ is the radial projection of the combined translational noise.
A contact event requires the pair to be approaching, $\dot r < 0$, and the
rate at which a given configuration arrives at contact is proportional to the
inward relative flux $|\dot r|$. The distribution of orientations
\emph{conditioned on contact} is therefore the bulk distribution reweighted
by that flux.

When the approach is dominated by self-propulsion rather than by
translational diffusion, that is for $\lambda/\tau_\mathrm{int} = v_0\sigma/2D_t \gg 1$,
the noise term in equation~\eqref{eq:rdot_free} may be neglected. With a 
uniform bulk distribution $1/4\pi^2$ the contact-conditioned distribution is
\begin{equation}
 p_0^{\rm c}(\psi_1,\psi_2)
 = \frac{1}{\mathcal{N}}\,
   \max\!\left(0,\ \cos\psi_2 - \cos\psi_1\right).
 \label{eq:p0_flux}
\end{equation}
The moments of $p_0^{\rm c}$ follow from elementary integration. We therefore 
define the integral 
\begin{equation}
 I(\psi_1) \equiv \int_0^{2\pi}\mathrm{d}\psi_2\,
 \max(0,\cos\psi_2 - c)
 = 2\sqrt{1-(\cos\psi_1)^2} - 2\psi_1 \cos\psi_1 .
 \label{eq:Mpsi}
\end{equation}
The normalisation of equation \eqref{eq:p0_flux} follows as $\mathcal{N} = 
\int_0^{2\pi}\mathrm{d}\psi_1\, I(\psi_1) = 16$, and for the first moment we find
$\int_0^{2\pi}\mathrm{d}\psi_1\,\cos\psi_1 I(\psi_1) = -\pi^2$, which yields
\begin{equation}
 \langle\cos\psi_1\rangle = -\frac{\pi^2}{16},
 \qquad
 \langle\cos\psi_2\rangle = +\frac{\pi^2}{16},
 \label{eq:cos_moments}
\end{equation}
where the second relation follows from the antisymmetry of the weight under
$\psi_1\leftrightarrow\psi_2$. The tangential moments vanish identically due to the 
oddness of $\sin\psi_i$ under $\psi_i \to -\psi_i$, i.e., $\langle\sin\psi_i
\rangle = 0$.

Consequently, the first Fourier coefficients
$c_1^{(i)} = \langle\exp(\mathrm{i}\psi_i(0))\rangle/\eta$ of
equation~\eqref{eq:p0distribution} are \emph{real} and satisfy
$c_1^{(1)} = -c_1^{(2)}$. For the limiting scenario of approaching particles 
considered here, they can be evaluated exactly, producing
\begin{equation}
 \eta_{\rm geo}\left(c_1^{(1)} - c_1^{(2)}\right)
 = -\frac{\pi^2}{8} \approx -1.234 ,
 \label{eq:eta_geo_app}
\end{equation}
to be compared with the value $-2$ attained for an ideal head-on approach
with $\psi_1 = \pi$, $\psi_2 = 0$. We note that because the $c_1^{(i)}$ are
real, the geometric bias contributes to the \emph{amplitudes} of the
$\mathcal{O}(\eta)$ terms in equations~\eqref{eq:Cdiag_full_final}
and~\eqref{eq:Coff_full_final} but not to their \emph{phases}: the phases
$\vartheta_\eta$ and $\vartheta_{2\omega}$ remain purely dynamical, set by
$\Delta$ and $\Delta_2$.

When the stochastic noise of equation~\eqref{eq:rdot_free} is considered 
the noise term adds an unbiased inward flux and therefore dilutes the weighting
in equation~\eqref{eq:p0_flux}: the magnitude of
equation~\eqref{eq:eta_geo_app} decreases monotonically as $\lambda/\tau_\mathrm{int}$
decreases, and $\pi^2/8$ is an upper bound on the
geometric bias.

In appendix~\ref{app:two_body_sim}, equation  \eqref{eq:H_def}, we introduce the 
head-on parameter $H$ to sort contact events in the simulations as 
$H=\left[\cos(\psi_i-\pi)+\cos\psi_j\right]/2$ where $\psi_k$ is the 
swimming direction of particle $k$ relative to the contact normal. This 
parameter is, up to a factor of two, exactly the collision-flux weight 
appearing in equation~\eqref{eq:p0_flux}. The free radial velocity is
$\dot r = -2v_0 H$, so $H>0$ denotes approach and $H<0$ veering away. The
contact-conditioned distribution of $H$ in the propulsion-dominated regime is
therefore $p^{\rm c}(H) \propto H\, p_0(H)$ for $H>0$, and $p^{\rm c}(H) = 0$ for 
$H<0$. The mean follows from equation  \eqref{eq:eta_geo_app} as
$\langle H\rangle = \pi^2/16$.

\section{Numerical simulation details}
\label{app:simulation}

\subsection{Angular Stochastic differential equation}
\label{app:angular_SDE}

Figures~\ref{fig:vacf_zeroth} and~\ref{fig:vacf_dyson} are produced by direct Euler-Maruyama 
integration of the stochastic differential equations~\eqref{eq:Sphi} and \eqref{eq:Stheta} in the 
contact-frame and under assumptions~\ref{ass:A1} and~\ref{ass:A2}. Each trajectory is 
initialised with $\varphi(0) = 0$ and with the initial orientations $\theta_1(0)$, 
$\theta_2(0)$ drawn independently and uniformly from $[0,2\pi)$. 

The velocity of particle 1 at each time step is 
$\mathbf{v}_1(t) = f(\mu_\mathrm{sym}\mathbf{1}+\mu_\mathrm{odd}
\boldsymbol{\epsilon})\, \hat{\mathbf{n}}(\varphi(t)) + v_0\hat{\mathbf{e}}
(\theta_1(t))$, where the noise term is dropped here since it does not 
contribute to the VACF for $t>0$. The VACF components are estimated as ensemble 
averages over $N_{\rm traj}$ independent trajectories
\begin{equation}
 C_v^{\rm diag}(t) = \frac{1}{2N_{\rm traj}} \sum_{k=1}^{N_{\rm traj}} \left[ 
 v_{1,x}^{(k)}(t)\,v_{1,x}^{(k)}(0) + v_{1,y}^{(k)}(t)\,v_{1,y}^{(k)}(0)
 \right],
\end{equation}
and similarly for $C_v^{\rm off}$. All simulations use a time step $\Delta t = 2\times 
10^{-3}$ for a total duration of $T=20$. For figure~\ref{fig:vacf_zeroth}, the contact force
takes values $f\in\{0.5,\,1.0,\,2.0\}$ in panel~(a) and the orbital frequencies $\omega_c\in
\{0.5,\,1.0,\,2.0\}$ are achieved by setting $\mu_\mathrm{odd} = \omega_c\sigma/(2f)$ in panels~(b) and~
(c), with $f=1.0$. For figure~\ref{fig:vacf_dyson}, $\mu_\mathrm{odd} = 1.0$, $f = 0.5$ (giving 
$\omega_c = 1.0$ and phase shift $\vartheta = \arctan(\omega_c/(D_r-\tau_\mathrm{int})) - \arctan(\kappa)
= -19.5^\circ$). We collect the simulation parameters in table~\ref{tab:sim_params}.

Panel~(e) of figure~\ref{fig:vacf_dyson} shows the smooth analytic envelope of $C_v^{\rm off}
(t)$. For $C_v^{\rm off}$ in the dressed $\mathcal{O}(\lambda^1)$, the two-component structure of the 
equation~\eqref{eq:Coff_full}, an oscillating term with amplitude $A_{ii}$ decaying at $\tau_\mathrm{int} + 
D_\varphi^{\rm swim}$ and a correction with amplitude $A_{is}$ decaying at $\tau_\mathrm{int}$, yields 
the smooth envelope
\begin{equation}
 \mathrm{env}[C_v^{\rm off}](t) = \sqrt{A_{ii}^2\,\mathrm{e}^{-2(\tau_\mathrm{int}+D_\varphi^{\rm 
 swim})t} + 2A_{ii}A_{is}\cos(\vartheta) \mathrm{e}^{-(2\tau_\mathrm{int}+D_\varphi^{\rm swim})t} 
 + A_{is}^2\,\mathrm{e}^{-2\tau_\mathrm{int} t}},
 \label{eq:app_envelope}
\end{equation}
where the fast memory term $\propto\exp(-D_r t)$ is neglected since $D_r = 2.20 \gg \tau_\mathrm{int}$. 
For the $\mathcal{O}(\lambda^0)$ dressed and undressed curves, the envelope is simply 
$A_{ii}\exp(-(\tau_\mathrm{int}+D_\varphi^{\rm swim})t)$ and $A_{ii}\exp(-\tau_\mathrm{int} t)$, respectively.

\subsection{Contact-resolved two-body simulations}
\label{app:two_body_sim}

The data shown in figure~\ref{fig:vacf_twobody} are produced
by Brownian dynamics simulations of $N=2$ particles in a two-dimensional
periodic box of side $L = 8\sigma$. The pair interacts through a harmonic
repulsion $f(r) = k(r_0\sigma - r) - f_\mathrm{att}$ for $r < r_0\sigma$ and
$f = 0$ otherwise, with $k = 5$, $r_0 = 3$ and a constant contact adhesion
$f_\mathrm{att} = 1.5$. The adhesive shell has the width $f_\mathrm{att}/k =
0.3\sigma$. Its role is to hold a pair together against the propulsion scale
$2v_0/\mu_\mathrm{sym}$ so that a contact lasts many orbital periods, which
is what the hard-contact assumption~\ref{ass:A1} supposes. We use $\mu_\mathrm{sym} = 1$
and $\kappa = \mu_\mathrm{odd}/\mu_\mathrm{sym} \in \{0.5, 1, 2, 4, 5, 8\}$,
with $v_0 = 0.5$ and $D_t = 0.05$ matching those of
figures~\ref{fig:vacf_zeroth} and~\ref{fig:vacf_dyson}, and 
$D_r = 0.05$. The integration timestep is
$\Delta t = 5\times10^{-4}$, and the production run follows an equilibration
of $T_\mathrm{equil} = 200$ time units.

A contact event begins when the pair separation first falls
below $r_\mathrm{trig} = 0.98\,r_0\sigma$ and ends when it exceeds
$r_\mathrm{out} = 1.3\,r_0\sigma$; the hysteresis between the two thresholds
prevents a single encounter from being counted repeatedly while the
separation fluctuates about the interaction range. Velocity correlations are
accumulated from the start of each event over a fixed lag window of $15$ time
units, independently of when the contact ends, so that the memory
contributions decaying at $D_r$ are not truncated by the contact itself.

As discussed in section~\ref{sec:second_harmonic}, following
equation~\eqref{eq:p0distribution}, the density correction to the VACF scales as
$|c_1^{(1)}-c_1^{(2)}|$, which depends on the relative orientations of
the swimming directions at the moment of first contact. 
We thus classify each contact event by a
 ``head-on-ness'' parameter 
\begin{equation}
 H = \frac{1}{2}\left[\cos(\psi_i(0)-\pi)+\cos\psi_j(0)\right],
 \label{eq:H_def}
\end{equation}
where $\psi_k(0) = \theta_k(0) - \varphi_{ij}(0)$ is the swimming direction
of particle $k$ relative to the contact normal at the start of the event.
Comparing with equation~\eqref{eq:C_eta}, $H$ is also
directly related to the first Fourier moment of the relative orientations, equation
\eqref{eq:p0distribution} as $H=-(c_1^{(1)} - c_1^{(2)})/2$.
The parameter $H$ ranges from $+1$ (perfectly head-on, $\psi_i = \pi$, $\psi_j =
0$) through $0$ (co-swimming, $\psi_i = \psi_j$, for which $c_1^{(1)} =
c_1^{(2)}$ and the density corrections vanish identically) to $-1$
(following).
We bin contact-events into four classes by the sign and magnitude of $H$: 
``head-on'': $0.5 < H \leq 1$, 
 ``approaching'': $0 < H \leq 0.5$, ``departing'': $-0.5 < H \leq 0$, 
 ``following'':  $-1 \leq H \leq -0.5$. 
For each class we separately report the VACF in figure ~\ref{fig:vacf_twobody},
the resulting linear relation between the odd correlation and $\langle H\rangle$
is shown in figure~\ref{fig:vacf_twobody}(c).

The simulation parameters are summarized in
table~\ref{tab:sim_params}.

\begin{table}[h]
\centering
\small
\setlength{\tabcolsep}{5pt}
\renewcommand{\arraystretch}{1.2}
\begin{tabular}{lccccc|ccc}
 \hline
 Figure & $v_0$ & $D_t$ & $D_r$ & $N_{\rm traj}$ & $T_{\rm run}$ & $\tau_\mathrm{int}$ & $\lambda$
 & $D_\varphi^{\rm swim}$ \\
 \hline
 \ref{fig:vacf_zeroth}~(a) & $0.10$ & $0.05$ & $0.50$ & $15\,000$ & $20$ & $0.10$ & $0.10$
 & $0.013$ \\
 \ref{fig:vacf_zeroth}~(b),(c) & $0.10$ & $0.05$ & $0.50$ & $15\,000$ & $20$ & $0.10$ & $0.10$
 & $0.013$ \\
 \ref{fig:vacf_dyson}~(a) & $0.70$ & $0.05$ & $2.20$ & $20\,000$ & $20$ & $0.10$ & $0.70$
 & $0.196$ \\
 \ref{fig:vacf_dyson}~(b)--(e) & $0.70$ & $0.05$ & $2.20$ & $20\,000$ & $20$ & $0.10$ & $0.70$
 & $0.196$ \\
 \ref{fig:vacf_twobody} & $0.50$ & $0.05$ & $0.05$ & $N=2$ & $15$ & $0.10$ & $0.50$
 & $0.714$ \\
 \hline
\end{tabular}
\caption{Simulation parameters for figures~\ref{fig:vacf_zeroth},
 \ref{fig:vacf_dyson}, and~\ref{fig:vacf_twobody}.
 All runs use $\sigma = 1$, $\mu_\mathrm{sym} = 1$, $\Delta t = 2\times 10^{-3}$
 (figures~\ref{fig:vacf_zeroth} and \ref{fig:vacf_dyson}) or
 $5\times 10^{-4}$ (figure~\ref{fig:vacf_twobody}).
 $\lambda = v_0/\sigma$, $\tau_\mathrm{int} = 2D_t/\sigma^2$,
 $D_\varphi^{\rm swim} = \lambda^2/(D_r+3\tau_\mathrm{int})$.
}
\label{tab:sim_params}
\end{table}

\providecommand{\newblock}{}

\end{document}